\documentclass[twocolumn,numberedappendix,twocolappendix]{openjournal}

\usepackage{graphicx}
\usepackage{amsmath}
\usepackage{txfonts}
\usepackage{booktabs}
\usepackage[colorlinks=true,allcolors=blue]{hyperref}

\graphicspath{{figures/}}

\newcommand{\lodestar}{\textsc{lodestar}}
\newcommand{\Lam}{\Lambda}

\newcommand{\AbNeedPct}{27}

\newcommand{\AbTau}{2.5}

\newcommand{\AdComp}{3}

\newcommand{\AdK}{8}
\newcommand{\AdMax}{81}

\newcommand{\AdMed}{2.8}
\newcommand{\AdMiss}{99.7}
\newcommand{\AdPNine}{35}

\newcommand{\AgBetter}{9}

\newcommand{\AgHr}{+11.1}

\newcommand{\AgHrSe}{5.1}

\newcommand{\AgJkMax}{+19.6}
\newcommand{\AgJkMin}{+9.0}
\newcommand{\AgLamLoso}{+4.4}

\newcommand{\AgLamLosoSe}{1.5}

\newcommand{\AgNg}{15}

\newcommand{\AgOncDt}{+0.16}

\newcommand{\AgOncObs}{2.5}
\newcommand{\AgOncObsHi}{5.0}
\newcommand{\AgOncObsLo}{1.3}
\newcommand{\AgOncPredHi}{2.9}
\newcommand{\AgOncPredLo}{2.3}

\newcommand{\AgPermN}{10\,000}
\newcommand{\AgPermNge}{28}

\newcommand{\AgPermP}{0.003}

\newcommand{\AgSOR}{0.64}

\newcommand{\AgSORhi}{0.84}
\newcommand{\AgSORlo}{0.48}

\newcommand{\AgTwfDt}{+0.16}

\newcommand{\AgTwfObs}{7.6}
\newcommand{\AgTwfObsHi}{35.2}
\newcommand{\AgTwfObsLo}{2.6}

\newcommand{\AgTwfPredHi}{3.5}
\newcommand{\AgTwfPredLo}{2.7}
\newcommand{\AgTwfTCold}{8.2}
\newcommand{\AgTwfTWarm}{5.7}

\newcommand{\BgOR}{0.62}
\newcommand{\BgORhi}{0.84}
\newcommand{\BgORlo}{0.46}

\newcommand{\BlDmag}{3}

\newcommand{\BlRad}{10}

\newcommand{\BlScoBl}{9.6}

\newcommand{\BlScoIso}{7.2}

\newcommand{\BlkOriOnehi}{0.78}
\newcommand{\BlkOriOnelo}{0.45}

\newcommand{\CkEmbBig}{0.4}
\newcommand{\CkEmbOneHi}{93}
\newcommand{\CkEmbOneLo}{39}

\newcommand{\CkEmbThreeHi}{9}
\newcommand{\CkEmbThreeLo}{3}

\newcommand{\CkInjPool}{40}
\newcommand{\CkInjTa}{0.61}
\newcommand{\CkInjTb}{0.61}
\newcommand{\CkInjTc}{0.61}

\newcommand{\CkKEightOR}{0.78}

\newcommand{\CkKFourOR}{0.83}

\newcommand{\CkKSixteenOR}{0.70}

\newcommand{\CkKTtOR}{0.61}

\newcommand{\CkOosOR}{0.58}
\newcommand{\CkOosORhi}{0.82}
\newcommand{\CkOosORlo}{0.41}

\newcommand{\CkPnPopG}{0.86}
\newcommand{\CkPnPopGhi}{1.06}
\newcommand{\CkPnPopGlo}{0.66}
\newcommand{\CkPnPopShare}{32}

\newcommand{\CkReOR}{0.63}
\newcommand{\CkReORhi}{0.81}
\newcommand{\CkReORlo}{0.49}

\newcommand{\CkSpaBlockA}{8}
\newcommand{\CkSpaBlockB}{16}
\newcommand{\CkSpaPermA}{6}
\newcommand{\CkSpaPermB}{23}
\newcommand{\CkSpaWaldA}{6}
\newcommand{\CkSpaWaldB}{20}

\newcommand{\CkThrHi}{0.63}
\newcommand{\CkThrLo}{0.57}

\newcommand{\CombShare}{13}
\newcommand{\CombShareHi}{22}
\newcommand{\CombShareLo}{5}

\newcommand{\EncB}{100}

\newcommand{\EncP}{0.05}

\newcommand{\ExAge}{8.8}

\newcommand{\ExtOR}{0.64}
\newcommand{\ExtORhi}{0.91}
\newcommand{\ExtORlo}{0.45}

\newcommand{\FigOriExp}{7.2}
\newcommand{\FigOriHi}{2.6}
\newcommand{\FigOriLo}{9.1}

\newcommand{\FuvAbove}{1}

\newcommand{\FuvHot}{1400}

\newcommand{\FuvJL}{0.58}
\newcommand{\FuvJLhi}{0.75}
\newcommand{\FuvJLlo}{0.45}
\newcommand{\FuvLit}{6}

\newcommand{\FuvMed}{7}

\newcommand{\GLamOR}{0.46}

\newcommand{\GOncOR}{0.71}

\newcommand{\GTwfOR}{0.56}

\newcommand{\GapScoPct}{16}

\newcommand{\HrCoreD}{0}
\newcommand{\HrCoreN}{123}

\newcommand{\InvCentre}{1.58}
\newcommand{\InvCentrehi}{2.01}
\newcommand{\InvCentrelo}{1.25}

\newcommand{\InvLamRho}{-0.77}
\newcommand{\InvLamSd}{0.59}
\newcommand{\InvLamSdhi}{0.78}
\newcommand{\InvLamSdlo}{0.45}

\newcommand{\InvSkyHalf}{0.97}

\newcommand{\InvSkyTwo}{0.83}

\newcommand{\KbgOri}{2500}
\newcommand{\KbgSco}{4000}
\newcommand{\KmAllGain}{-1.1}
\newcommand{\KmAllGainSe}{0.6}
\newcommand{\KmAllN}{1523}

\newcommand{\KmAllOR}{0.92}
\newcommand{\KmAllORhi}{1.16}
\newcommand{\KmAllORlo}{0.73}

\newcommand{\Kmax}{32}
\newcommand{\Kmin}{4}

\newcommand{\LgRho}{+0.20}

\newcommand{\LgWith}{0.47}

\newcommand{\LtMaxChange}{0.11}

\newcommand{\LtRelOri}{0.4}

\newcommand{\NClaims}{217}
\newcommand{\NDraws}{30}

\newcommand{\OriMedOR}{0.61}
\newcommand{\OriMedORhi}{0.81}
\newcommand{\OriMedORlo}{0.46}

\newcommand{\OriN}{1155}
\newcommand{\OriNd}{83}

\newcommand{\OriOR}{0.62}

\newcommand{\OriP}{0.002}

\newcommand{\OvUsDiscPct}{57}

\newcommand{\OvUsPct}{39}
\newcommand{\PhOriTwoHi}{0.58}
\newcommand{\PhOriTwoLo}{0.14}
\newcommand{\PhUnAvg}{+103.4}
\newcommand{\PhUnAvgHi}{+161.2}
\newcommand{\PhUnAvgLo}{+53.0}

\newcommand{\PhUnShallow}{+67}
\newcommand{\PhUnSteep}{+86}

\newcommand{\PhUsNg}{9}
\newcommand{\PhUsOne}{+20.1}
\newcommand{\PhUsOneHi}{+55.0}
\newcommand{\PhUsOneLo}{-15.7}

\newcommand{\PhUsTwo}{+24.2}

\newcommand{\PhUsTwoHi}{+57.2}
\newcommand{\PhUsTwoLo}{-9.4}

\newcommand{\PhWoAgeMax}{+105}
\newcommand{\PhWoAgeMin}{+98}
\newcommand{\PhWoFive}{-34.1}
\newcommand{\PhWoFiveSe}{6.3}

\newcommand{\PhWoNg}{20}
\newcommand{\PhWoOne}{+90.2}
\newcommand{\PhWoOneHi}{+162.7}
\newcommand{\PhWoOneLo}{+19.2}
\newcommand{\PhWoOneP}{0.0005}
\newcommand{\PhWoOneSe}{11.0}

\newcommand{\PhWoSixOR}{1.73}
\newcommand{\PhWoSixORhi}{2.30}
\newcommand{\PhWoSixORlo}{1.35}
\newcommand{\PhWoThree}{-4.1}
\newcommand{\PhWoThreeSe}{3.7}
\newcommand{\PhWoTwo}{+98.0}
\newcommand{\PhWoTwoBetter}{17}
\newcommand{\PhWoTwoHi}{+162.4}
\newcommand{\PhWoTwoLo}{+43.6}
\newcommand{\PhWoTwoSe}{8.4}
\newcommand{\PhWoUnAvg}{+95.7}
\newcommand{\PhWoUnAvgHi}{+157.4}
\newcommand{\PhWoUnAvgLo}{+44.3}

\newcommand{\PrJointCoef}{+0.20}

\newcommand{\PrJointSe}{0.15}
\newcommand{\PrOriAgeCv}{+0.4}

\newcommand{\PrOriAgeCvSe}{2.0}
\newcommand{\PrOriAgeOR}{1.25}
\newcommand{\PrOriAgeORhi}{1.61}
\newcommand{\PrOriAgeORlo}{0.98}
\newcommand{\PrOriFuvDoseCv}{+0.6}

\newcommand{\PrOriFuvDoseCvSe}{1.9}
\newcommand{\PrOriFuvDoseOR}{1.29}
\newcommand{\PrOriFuvDoseORhi}{1.75}
\newcommand{\PrOriFuvDoseORlo}{0.96}
\newcommand{\PrOriFuvNowCv}{-1.3}

\newcommand{\PrOriFuvNowCvSe}{1.3}
\newcommand{\PrOriFuvNowOR}{1.20}
\newcommand{\PrOriFuvNowORhi}{1.65}
\newcommand{\PrOriFuvNowORlo}{0.87}
\newcommand{\PrOriIntCv}{+0.5}

\newcommand{\PrOriIntCvSe}{2.5}
\newcommand{\PrOriIntOR}{1.44}
\newcommand{\PrOriIntORhi}{1.99}
\newcommand{\PrOriIntORlo}{1.04}
\newcommand{\PrOriLamCv}{+7.7}
\newcommand{\PrOriLamCvBhi}{+17.8}
\newcommand{\PrOriLamCvBlo}{-1.8}
\newcommand{\PrOriLamCvSe}{4.1}
\newcommand{\PrOriLamOR}{0.59}
\newcommand{\PrOriLamORhi}{0.78}
\newcommand{\PrOriLamORlo}{0.45}
\newcommand{\PrOriN}{1155}
\newcommand{\PrOriNd}{83}
\newcommand{\PrOriNowCv}{+3.0}

\newcommand{\PrOriNowCvSe}{2.6}
\newcommand{\PrOriNowOR}{0.73}
\newcommand{\PrOriNowORhi}{0.93}
\newcommand{\PrOriNowORlo}{0.57}
\newcommand{\PrOriOffset}{-0.03}
\newcommand{\PrOriPeakCv}{+1.6}

\newcommand{\PrOriPeakCvSe}{2.7}
\newcommand{\PrOriPeakOR}{1.39}
\newcommand{\PrOriPeakORhi}{1.82}
\newcommand{\PrOriPeakORlo}{1.06}
\newcommand{\PrOriPhAgeCv}{+0.3}

\newcommand{\PrOriPhAgeCvSe}{1.6}
\newcommand{\PrOriPhAgeOR}{0.81}
\newcommand{\PrOriPhAgeORhi}{1.06}
\newcommand{\PrOriPhAgeORlo}{0.62}
\newcommand{\PrOriTauCv}{-0.2}

\newcommand{\PrOriTauCvSe}{2.6}
\newcommand{\PrOriTauOR}{1.41}
\newcommand{\PrOriTauORhi}{1.93}
\newcommand{\PrOriTauORlo}{1.03}

\newcommand{\PrUscAgeCv}{-1.0}

\newcommand{\PrUscAgeCvSe}{0.4}
\newcommand{\PrUscAgeOR}{1.03}
\newcommand{\PrUscAgeORhi}{1.24}
\newcommand{\PrUscAgeORlo}{0.86}

\newcommand{\PrUscFuvDoseCv}{-1.4}

\newcommand{\PrUscFuvDoseCvSe}{0.9}
\newcommand{\PrUscFuvDoseOR}{1.08}
\newcommand{\PrUscFuvDoseORhi}{1.30}
\newcommand{\PrUscFuvDoseORlo}{0.90}
\newcommand{\PrUscFuvNowCv}{-2.1}

\newcommand{\PrUscFuvNowCvSe}{1.7}
\newcommand{\PrUscFuvNowOR}{1.10}
\newcommand{\PrUscFuvNowORhi}{1.30}
\newcommand{\PrUscFuvNowORlo}{0.93}
\newcommand{\PrUscIntCv}{-0.9}

\newcommand{\PrUscIntCvSe}{0.5}
\newcommand{\PrUscIntOR}{0.96}
\newcommand{\PrUscIntORhi}{1.14}
\newcommand{\PrUscIntORlo}{0.81}
\newcommand{\PrUscLamCv}{-1.0}

\newcommand{\PrUscLamCvSe}{0.6}
\newcommand{\PrUscLamOR}{0.95}
\newcommand{\PrUscLamORhi}{1.12}
\newcommand{\PrUscLamORlo}{0.81}
\newcommand{\PrUscN}{1033}
\newcommand{\PrUscNd}{257}
\newcommand{\PrUscNowCv}{-1.3}

\newcommand{\PrUscNowCvSe}{0.5}
\newcommand{\PrUscNowOR}{0.97}
\newcommand{\PrUscNowORhi}{1.13}
\newcommand{\PrUscNowORlo}{0.83}
\newcommand{\PrUscOffset}{+0.17}
\newcommand{\PrUscPeakCv}{-0.9}

\newcommand{\PrUscPeakCvSe}{0.4}
\newcommand{\PrUscPeakOR}{0.97}
\newcommand{\PrUscPeakORhi}{1.14}
\newcommand{\PrUscPeakORlo}{0.82}

\newcommand{\PrUscPhAgeOR}{1.67}

\newcommand{\PrUscTauCv}{-1.0}

\newcommand{\PrUscTauCvSe}{0.3}
\newcommand{\PrUscTauOR}{0.98}
\newcommand{\PrUscTauORhi}{1.16}
\newcommand{\PrUscTauORlo}{0.83}
\newcommand{\PwNFixed}{4\,000}
\newcommand{\PwNHeld}{200}

\newcommand{\PwTaOri}{83}
\newcommand{\PwTaPred}{51}
\newcommand{\PwTaThree}{0.9}
\newcommand{\PwTaThreeHalf}{10}

\newcommand{\PwTaThreeNull}{45}
\newcommand{\PwTaTwo}{32}
\newcommand{\PwTaTwoFp}{2.2}

\newcommand{\PwUsFp}{3}
\newcommand{\PwUsHeldFp}{0}
\newcommand{\PwUsHeldOri}{98}
\newcommand{\PwUsHeldSev}{61}

\newcommand{\PwUsOri}{100}

\newcommand{\RcDmDiscs}{-0.27}
\newcommand{\RcDmStars}{-0.11}
\newcommand{\RcPMean}{0.42}
\newcommand{\RcPSlope}{0.03}

\newcommand{\ResORhi}{0.97}
\newcommand{\ResORlo}{0.47}

\newcommand{\RfAgeDt}{+0.012}
\newcommand{\RfAgeDtErr}{0.008}
\newcommand{\RfAgeGamDt}{+0.272}
\newcommand{\RfAgeGamErr}{0.240}
\newcommand{\RfAgeGamN}{41}
\newcommand{\RfAgeLgDt}{+0.013}
\newcommand{\RfAgeLgErr}{0.022}
\newcommand{\RfAgeLgN}{129}
\newcommand{\RfAgeNeed}{+0.069}
\newcommand{\RfAgeNeedX}{6}
\newcommand{\RfAgePhDt}{+0.012}
\newcommand{\RfAgePhErr}{0.009}
\newcommand{\RfAgePhN}{622}
\newcommand{\RfAgeRatHi}{1.58}
\newcommand{\RfAgeRatLo}{1.47}
\newcommand{\RfAgeRatMax}{2.1}
\newcommand{\RfAgeShare}{18}
\newcommand{\RfAgeShareHi}{41}
\newcommand{\RfAgeShareLo}{-6}
\newcommand{\RfCenAny}{76}
\newcommand{\RfCenFull}{84}
\newcommand{\RfCenNOther}{39}
\newcommand{\RfCenOther}{46}

\newcommand{\RfDcCompUnique}{-0.1}
\newcommand{\RfDcDist}{+5.7}
\newcommand{\RfDcDistCold}{+8.2}
\newcommand{\RfDcDistShare}{73}
\newcommand{\RfDcLam}{+6.9}

\newcommand{\RfDcLamSe}{4.1}
\newcommand{\RfDcLamUnique}{+1.9}

\newcommand{\RfJLone}{+101.3}
\newcommand{\RfJLoneHi}{+157.2}
\newcommand{\RfJLoneLo}{+49.5}

\newcommand{\RfJLoneTau}{-9.2}
\newcommand{\RfJLoneTauHi}{-0.3}
\newcommand{\RfJLoneTauLo}{-17.6}
\newcommand{\RfJLthreeL}{+6.2}
\newcommand{\RfJLthreeLHi}{+17.8}
\newcommand{\RfJLthreeLLo}{-5.1}

\newcommand{\RfJN}{4\,546}
\newcommand{\RfJNg}{55}
\newcommand{\RfJTone}{+106.7}
\newcommand{\RfJToneHi}{+166.1}
\newcommand{\RfJToneLo}{+55.4}
\newcommand{\RfJToneOri}{+19.6}

\newcommand{\RfJToneSc}{+89.3}

\newcommand{\RfJToneTau}{-2.2}

\newcommand{\RfJTthreeT}{+0.8}
\newcommand{\RfJTthreeTHi}{+8.0}
\newcommand{\RfJTthreeTLo}{-7.3}

\newcommand{\RfJTvLTau}{+7.0}
\newcommand{\RfJTvLTauHi}{+12.4}
\newcommand{\RfJTvLTauLo}{+1.8}
\newcommand{\RfLamOnlyHi}{0.88}
\newcommand{\RfLamOnlyLo}{0.24}

\newcommand{\RfLamOnlyNd}{19}
\newcommand{\RfLamOnlyOR}{0.46}
\newcommand{\RfNoLamHi}{1.30}
\newcommand{\RfNoLamLo}{0.54}

\newcommand{\RfNoLamOR}{0.85}
\newcommand{\RfNoLamP}{0.43}
\newcommand{\RfResBlkHi}{0.99}
\newcommand{\RfResBlkLo}{0.44}
\newcommand{\RfResBlkP}{0.046}
\newcommand{\RfResNboot}{4\,000}
\newcommand{\RfResOR}{0.68}
\newcommand{\RfTauFrac}{-0.12}
\newcommand{\RfTauFracHi}{0.54}
\newcommand{\RfTauFracLo}{-0.77}
\newcommand{\RfTauHi}{3.6}
\newcommand{\RfTauLo}{2.1}
\newcommand{\RfTauMyr}{2.6}
\newcommand{\RfUsAge}{+0.4}

\newcommand{\RfUsAgeSe}{5.1}
\newcommand{\RfUsAgeTwo}{0.52}
\newcommand{\RfUsAgeTwoHi}{1.05}
\newcommand{\RfUsAgeTwoLo}{0.26}

\newcommand{\RvTwfColdSd}{0.76}

\newcommand{\RvTwfWarmSd}{1.91}
\newcommand{\ScAgeAltMax}{+111}
\newcommand{\ScAgeAltMin}{+100}

\newcommand{\ScAgeMax}{12.5}
\newcommand{\ScAgeMin}{2.8}
\newcommand{\ScAgeTwo}{0.24}
\newcommand{\ScAgeTwohi}{0.35}
\newcommand{\ScAgeTwolo}{0.16}
\newcommand{\ScDryMax}{3}

\newcommand{\ScEightOR}{0.65}

\newcommand{\ScEmbTwo}{+30.3}
\newcommand{\ScEmbTwoHi}{+46.6}
\newcommand{\ScEmbTwoLo}{+13.9}

\newcommand{\ScFive}{-47.9}

\newcommand{\ScFiveSe}{7.2}

\newcommand{\ScFourOR}{0.72}

\newcommand{\ScFracMid}{9}
\newcommand{\ScFracOld}{3}
\newcommand{\ScFracYoung}{20}
\newcommand{\ScN}{3\,547}
\newcommand{\ScNd}{253}
\newcommand{\ScNg}{29}
\newcommand{\ScOne}{+100.8}

\newcommand{\ScOneHi}{+158.0}
\newcommand{\ScOneLo}{+49.4}

\newcommand{\ScOneOR}{0.61}

\newcommand{\ScOneP}{0.0001}

\newcommand{\ScOnePermMax}{+66.3}
\newcommand{\ScOnePermN}{10\,000}
\newcommand{\ScOneSe}{13.0}

\newcommand{\ScPwFullOri}{89}
\newcommand{\ScPwFullTau}{74}

\newcommand{\ScRho}{-0.46}
\newcommand{\ScSecMax}{+118}
\newcommand{\ScSecMin}{+28}

\newcommand{\ScSixOR}{1.83}
\newcommand{\ScSixORhi}{2.20}
\newcommand{\ScSixORlo}{1.59}

\newcommand{\ScThree}{-5.6}

\newcommand{\ScThreeSe}{4.2}
\newcommand{\ScTwo}{+104.5}
\newcommand{\ScTwoBetter}{24}

\newcommand{\ScTwoHi}{+162.8}
\newcommand{\ScTwoLo}{+54.1}
\newcommand{\ScTwoMaxG}{19.8}

\newcommand{\ScTwoOR}{0.84}

\newcommand{\ScTwoSe}{11.4}
\newcommand{\ScWithinCv}{+5.2}
\newcommand{\ScWithinCvSe}{3.6}
\newcommand{\ScWithinOR}{1.33}
\newcommand{\ScWithinORhi}{1.74}
\newcommand{\ScWithinORlo}{1.07}

\newcommand{\ScoExpOR}{0.96}
\newcommand{\ScoExpORhi}{1.14}
\newcommand{\ScoExpORlo}{0.81}

\newcommand{\ScoWallOR}{1.15}
\newcommand{\ScoWallORhi}{1.23}
\newcommand{\ScoWallORlo}{1.08}

\newcommand{\SpWwDrOR}{0.68}
\newcommand{\SpWwDrORage}{0.69}

\newcommand{\SxHi}{0.65}
\newcommand{\SxLo}{0.22}
\newcommand{\SxOR}{0.47}

\newcommand{\SyOriBase}{7}
\newcommand{\SyOriOR}{0.65}

\newcommand{\SyOriPred}{0.92}

\newcommand{\SyScBase}{7}
\newcommand{\SyScOR}{1.83}

\newcommand{\SyScPred}{1.29}

\newcommand{\SyTaBase}{47}
\newcommand{\SyTaOR}{1.23}

\newcommand{\SyTaPred}{1.47}

\newcommand{\SyUscOR}{1.09}

\newcommand{\SyUscPred}{1.10}

\newcommand{\TaAgeLo}{1.3}
\newcommand{\TaAgeTestHi}{3.4}

\newcommand{\TaCalOne}{12}

\newcommand{\TaKbg}{250}

\newcommand{\TaN}{208}

\newcommand{\TaOR}{1.23}
\newcommand{\TaORhi}{1.90}
\newcommand{\TaORlo}{0.91}

\newcommand{\TaPermP}{0.57}
\newcommand{\TaPred}{1.47}

\newcommand{\TaROR}{0.92}
\newcommand{\TaRORhi}{1.31}
\newcommand{\TaRORlo}{0.68}

\newcommand{\TaRTr}{-13.6}
\newcommand{\TaRTrSe}{5.1}

\newcommand{\TaRho}{-0.58}
\newcommand{\TaRuwe}{36}
\newcommand{\TaTr}{-8.2}

\newcommand{\TaTrSe}{3.7}
\newcommand{\TaWOR}{1.20}
\newcommand{\TaWORhi}{2.36}
\newcommand{\TaWORlo}{0.58}

\newcommand{\TauConst}{+8.2}
\newcommand{\TauConstSe}{3.8}

\newcommand{\TbAgeMed}{9.1}

\newcommand{\TbN}{4870}
\newcommand{\TbNowMed}{2.8}

\newcommand{\TbPEncMax}{0.6}
\newcommand{\TbPEncTop}{0.08}
\newcommand{\TbPeakMax}{836}
\newcommand{\TbPeakMed}{22.4}

\newcommand{\USN}{1033}
\newcommand{\USNd}{257}

\newcommand{\USOR}{0.97}
\newcommand{\USORhi}{1.07}
\newcommand{\USORlo}{0.88}

\newcommand{\UfDoseOR}{1.08}
\newcommand{\UfDoseORhi}{1.30}
\newcommand{\UfDoseORlo}{0.90}

\newcommand{\UmAgeLoso}{+16.2}
\newcommand{\UmAgeLosoHi}{+32.6}
\newcommand{\UmAgeLosoLo}{+2.1}
\newcommand{\UmAgeLosoSe}{3.8}
\newcommand{\UmAgeTwo}{0.28}
\newcommand{\UmAgeTwohi}{0.58}
\newcommand{\UmAgeTwolo}{0.14}

\newcommand{\UmFTau}{1.81}

\newcommand{\UmKLamLoso}{+2.1}

\newcommand{\UmKLamLosoSe}{1.7}

\newcommand{\UmNK}{783}

\newcommand{\UmNKg}{15}
\newcommand{\UmNU}{1112}

\newcommand{\UmPOne}{+8.6}
\newcommand{\UmPOneBhi}{+17.4}
\newcommand{\UmPOneBlo}{+0.4}
\newcommand{\UmPOneSe}{4.0}
\newcommand{\UmTrLam}{-41.6}
\newcommand{\UmTrLamSe}{10.6}

\newcommand{\UscPermP}{0.23}
\newcommand{\ValAmpAUC}{0.79}
\newcommand{\ValBase}{0.24}

\newcommand{\ValFAPrec}{0.33}
\newcommand{\ValFARec}{0.03}

\newcommand{\ValTTRec}{0.16}
\newcommand{\ValVYPrec}{0.25}

\newcommand{\VcOncColdS}{0.73}

\newcommand{\VcOncMidS}{1.70}

\newcommand{\VcRemoved}{27}

\newcommand{\VcTwfColdD}{2}
\newcommand{\VcTwfColdF}{0.7}

\newcommand{\VcTwfColdN}{278}
\newcommand{\VcTwfColdS}{0.53}
\newcommand{\VcTwfColdW}{35}
\newcommand{\VcTwfHotS}{1.11}

\newcommand{\VcTwfWarmD}{25}
\newcommand{\VcTwfWarmF}{5.4}

\newcommand{\VcTwfWarmN}{459}

\newcommand{\WCut}{4.0}

\newcommand{\WSpRec}{34}
\newcommand{\WSpTot}{55}

\newcommand{\WVTwoAnyPrec}{0.99}

\makeatletter
\long\def\@makecaption#1#2{%
 \noindent\begin{minipage}{0.9999\linewidth}%
   \if\csname ftype@\@captype\endcsname 2
   \vskip 2ex{\centering\@table@type@size{\@eapj@cap@font #1}\par}%
   \noindent\footnotesize #2\par\medskip
   \else
   \vspace*{\abovecaptionskip}\noindent\footnotesize #1 #2\par\vskip \belowcaptionskip
   \fi
 \end{minipage}\par
}
\makeatother

\begin{document}

\title{When stellar density traces age: Protoplanetary discs in Orion,
       Sco-Cen and Taurus}

\author{J. Salgado}
\affiliation{SKA Observatory, Jodrell Bank, Lower Withington, Macclesfield,
             SK11 9FT, United Kingdom}
\email{jesus.salgado@skao.int}

\begin{abstract}
Protoplanetary discs are often rarer where young stars are crowded, and this is
read as a sign that close encounters or the ultraviolet light of massive stars
destroy them. But associations are mixtures of populations of different ages,
and disc fractions fall steeply with age. With \textit{Gaia} DR4 densities
relative to each star's surroundings in three dimensions and infrared disc
censuses, we find that the correlation between relative density and disc
occurrence reverses sign between regions: discs are rarer in the dense parts of
Orion, whose dense cores are older, and commoner in those of
Sco-Cen, whose dense parts are its youngest. To tell age from environment we
ask which relation, measured in one region, predicts the discs of another. The
age dependence of disc fraction measured in Orion, transferred to Sco-Cen with
its slope fixed in a test specified before the Sco-Cen disc data were examined,
improves the predictions for \ScTwoBetter\ of its \ScNg\ subgroups. It persists
in a check made afterwards that excludes Upper Scorpius (\PhWoTwoBetter\ of the
remaining \PhWoNg\ subgroups). Orion's relative-density dependence, transferred
in the same way, makes the predictions worse across Sco-Cen. In Taurus, whose
tested subgroups are only \TaAgeLo--\TaAgeTestHi~Myr old, Orion's age slope is
too steep. In Orion and Upper Scorpius, where environmental histories can be
reconstructed, none of the quantities tested (present and past
densities, encounter rates and far-ultraviolet doses) predicts the loss of
strong inner discs. These results concern strong inner discs after gas
expulsion; they do not exclude disc loss in the embedded phase, or environmental
effects on disc masses, sizes and outer discs. Apparent environmental effects
on discs, as on planetary systems, can be the age structure of the populations
compared, and transferring a relation from one region to another is a simple
test that tells the two apart.
\end{abstract}


\maketitle

\section{Introduction}

Most stars are born in groups, and their planet-forming discs spend their first
few million years among neighbours. Neighbours can shorten a disc's life: a
close passage truncates it, and the far-ultraviolet (FUV) light of a massive
star evaporates it from the outside \citep{winter2018,parker2020,winter2022}.
How much this matters is one of the open links between star formation and
planet formation. The clearest evidence comes from disc masses near O stars:
millimetre dust masses are lower close to $\theta^1$~Ori~C in the Orion Nebula
Cluster \citep{mann2014,eisner2018}, decline towards $\sigma$~Ori
\citep{ansdell2017,mauco2023} and fall with the FUV field across Orion~A
\citep{vanterwisga2023}, and disc fractions are lower near the massive stars of
NGC~6611 and Cygnus~OB2 \citep{guarcello2007,guarcello2023}.

Most young stars, though, live in looser associations, where the evidence is
usually a correlation: discs are rarer, or commoner, where the stars are more
crowded. Such a correlation has a weakness. An association is not one
population but several, formed over a few million years and now overlapping on
the sky \citep{blaauw1964,kounkel2018}, and disc fractions fall steeply over
exactly that time \citep{mamajek2009}. If the dense parts of a region are its
older populations, discs will be rarer there whatever the environment does; if
they are its younger ones, discs will be commoner. A density--disc correlation
can therefore record how a region was built rather than what its environment
did. The same concern has been raised for planetary systems, where an apparent
link between stellar clustering and planet properties may reflect the ages of
the host stars \citep{winter2020,mustill2021}.

\begin{figure*}
\centering
\includegraphics[width=\textwidth]{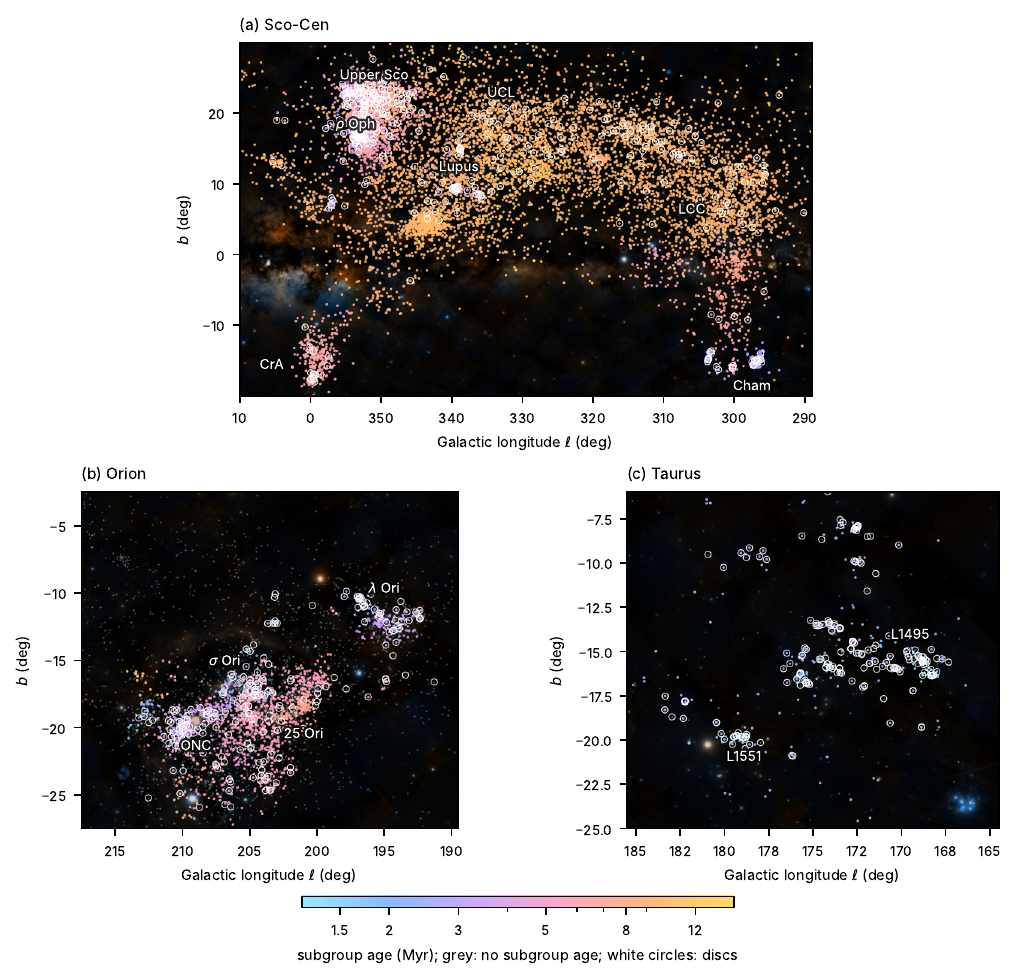}
\caption{The three regions on the sky, over colour images from the Second
  Digitized Sky Survey (DSS2). Members are coloured by the age of their subgroup
  (Sco-Cen, \citealt{ratzenbock2023b}; Orion, \citealt{kounkel2018}, grey where a
  star belongs to none of their subgroups; Taurus, \citealt{krolikowski2021});
  white circles mark stars with discs (WISE strong discs in Sco-Cen and Orion,
  the census of \citealt{esplin2019} in Taurus). In Sco-Cen the discs gather in
  the young subgroups near the clouds, $\rho$~Oph, Lupus, Chamaeleon and Corona
  Australis, which are also its densest parts; in Orion they are scarce in the
  older population of 25~Ori.}
\label{fig:regions}
\end{figure*}

Correlations alone cannot tell these readings apart, but transfers can. If the
environment removes discs, the relation between density and discs measured in
one region should predict the discs of another where the environment is
similar, and the quantities that trace the environment, today or in the past,
should predict which stars keep their discs. If the pattern records the ages of
the populations, it is the dependence of disc fraction on age that should
transfer from one region to another, while the density relation should fail
wherever the age structure differs. We put this to the test in regions with
different histories (Fig.~\ref{fig:regions}): Orion, whose dense cores are
older, and Taurus and Sco-Cen, whose dense parts are their youngest; within
Sco-Cen, Upper Scorpius, where density and age are barely related, has the
deepest disc census. For every star we measure its density relative to its
surroundings in three dimensions with \textit{Gaia} DR4 \citep{gaiadr4} and the
\lodestar\ statistic \citep{salgado2026}, and follow its past density,
encounter rate and FUV dose back along its track. We score each quantity by how
well it predicts discs it has not seen, within a region and, as the central
test, after transferring the slope of a relation measured in Orion to another
region, with the other terms of the model refitted there.
Whenever a test could be specified before the disc data were used, we committed
it to the public code repository first and report it whichever way it went.

\begin{figure*}
\centering
\includegraphics[width=\textwidth]{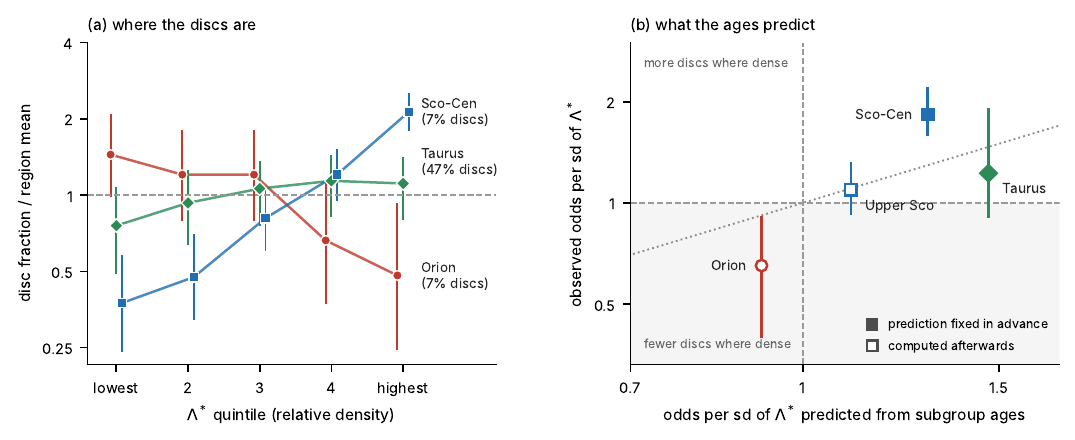}
\caption{Discs follow the age structure, not the density. (a) The fraction of
  stars with discs in quintiles of the density contrast $\Lam^*$, relative to
  each region's mean (\SyOriBase\%, \SyTaBase\% and \SyScBase\% of the stars have
  discs in Orion, Taurus and Sco-Cen), with 95\% intervals: discs become rarer
  with density in Orion and commoner in Sco-Cen. (b) The odds of a disc per
  standard deviation of $\Lam^*$, comparing stars only with others of the same
  colour (and brightness, for the WISE census), against the odds that the
  subgroups' ages alone would produce, $\exp(\beta s)$: $\beta$ is Orion's age
  coefficient per dex (\UmAgeTwo\ per factor two) and $s$ the change, per
  standard deviation of $\Lam^*$, of the log age of each star's subgroup in that
  region. Only differences between subgroups enter, no age gradient within
  them. Bars are 95\% intervals from sky blocks. Filled symbols are predictions fixed before the disc data were
  examined (Taurus, Sco-Cen); open symbols were computed afterwards (Orion, where
  the age relation was measured, and Upper Scorpius, the part of Sco-Cen with
  a deeper census). The dotted line is equality.}
\label{fig:reversal}
\end{figure*}

The correlation between relative density and discs that motivates the study
reverses sign between
regions, and in each region the sign follows the age structure
(Fig.~\ref{fig:reversal}). The transfers decide between the readings. The age
dependence of disc fraction measured in Orion, with its slope fixed, predicts
the disc fractions of Sco-Cen's subgroups, which it has never seen, while the
dependence on relative density measured in Orion fails there. In Orion and Upper Scorpius,
where we reconstruct the stars' environmental histories after the gas was
expelled, none of them predicts the loss of strong inner discs.

\section{Data and tests}\label{sec:data}

\paragraph{Stars and groups.} In Orion we use the pre-main-sequence stars of
\citet{zari2018} and in Sco-Cen the members of the SigMA census
\citep{ratzenbock2023}, both with reliable astrometry in \textit{Gaia} DR3 and
DR4, as in \citet{salgado2026}; sources missing from the archive's table of
neighbours between releases (\GapScoPct\% of the Sco-Cen members) are taken by
their DR3 identifier. In Taurus we use the members and subgroups of
\citet{krolikowski2021} with the same astrometric cuts. The Orion groups are the
four structures that \lodestar\ detects as overdense, the ONC, 25~Ori/OB1a,
$\lambda$~Ori and $\sigma$~Ori; their finer subgroups are the clusters that
\citet{kounkel2018} found in \textit{Gaia} astrometry independently of our
density measure and of the discs. In Sco-Cen the groups are the SigMA groups.

\paragraph{Density.} $\Lam^*$ is the base-2 logarithm of the number of
neighbours within a star's $k$-th neighbour radius, relative to the number
expected from the density of its own surroundings (its \KbgOri\ nearest
neighbours in Orion, \KbgSco\ in Sco-Cen), at the scale $k$ between \Kmin\ and
\Kmax\ where the excess is most significant. One unit is a factor two in density
relative to the surroundings, not in absolute density. With DR4 parallaxes it
is measured in three dimensions.

\paragraph{Discs.} DR4's own young-star indicators do not track discs at these
ages (Appendix~\ref{app:robust}), so we use infrared excesses. In Orion and
Sco-Cen a uniform WISE classifier flags a disc when the W1$-$W2 excess over the
photosphere at the star's BP$-$RP exceeds \WCut$\sigma$. It sees strong inner
discs: of the discs of \citet{luhman2020} in Upper Scorpius it finds
\RfCenFull\% of the full ones but \RfCenOther\% of the \RfCenNOther\
transitional and evolved ones (\RfCenAny\% of all), at a precision of
\WVTwoAnyPrec, and \WSpRec\ of \WSpTot\ Spitzer discs in the Orion clouds. Because a bright neighbour inflates the flag, we use stars with no
\textit{Gaia} neighbour within \BlRad\arcsec\ brighter than $G+\BlDmag$. Upper
Scorpius and Taurus have deeper censuses by the same group, \citet{luhman2020}
and \citet{esplin2019}, which count all discs, full, transitional and evolved.

\paragraph{Ages.} The ages of the subgroups come from the literature: the
colour--magnitude ages of \citet{kounkel2018} in Orion, the isochrone ages of
\citet{ratzenbock2023b} in Sco-Cen and those of \citet{krolikowski2021} in
Taurus. They are independent of our disc labels, but they rest on stellar
models and the ages of different regions are not on one absolute scale. The
tests use them as logarithms centred on each region's mean, so they depend on
the relative ages of the subgroups within a region, not on their absolute
values; a scale that stretched or compressed the age differences would still
change them. The three catalogues share no subgroups, so their offsets cannot be
measured here; for the same Sco-Cen subgroups the four estimates of
\citet{ratzenbock2023b} differ by median factors of \RfAgeRatLo--\RfAgeRatHi\
(up to \RfAgeRatMax), and the tests give the same results with each
(Sect.~\ref{sec:regions}).

\paragraph{Tests.} We compare stars with and without discs only within strata
of group and colour (a proxy for mass) and, for the WISE census, brightness. The
association is the odds of a disc per unit (or standard deviation) of $\Lam^*$
in a logistic model with one term per stratum; its interval comes from
resampling 1-degree sky blocks, which simulations show to be the least
anti-conservative choice for clustered stars (Appendix~\ref{app:checks}). We
then score each quantity by the log-likelihood of discs it has not seen, in
three ways: over held-out sky blocks, with each star's subgroup known; for whole
subgroups left out of the fit, whose disc fractions must be predicted from their
ages and their stars' colours alone; and by transferring the slope of a
relation fitted in one region to another. The model is a logistic regression with a random
intercept for each subgroup. When whole subgroups are predicted, the
independent units are the subgroups, not the stars: the gains are summed over
many stars, so we judge them by resampling the subgroups and by permuting the
ages among them, and quote the per-star standard errors only as a measure of
precision. A transferred relation keeps only its slope:
Orion's coefficient enters as a fixed offset, while the intercept, the colour
and brightness terms and the spread between subgroups are refitted in the
target region, for each held-out subgroup on the other subgroups only, so that
none of its own discs is used. The gain is measured against the same model
without the offset, so it credits the transferred slope alone. Orion's
coefficient is used at its estimate; Appendix~\ref{app:regions} carries its
uncertainty into the predictions. Tests fixed in advance were the past-density and
FUV tests in Upper Scorpius, the Orion test with the subgroups of
\citet{kounkel2018}, the joint model and the Taurus and Sco-Cen tests; the
others are described as made afterwards.

\section{Orion: fewer discs where the stars are crowded}\label{sec:orion}

\subsection{The association}\label{sec:results}
Within Orion's four groups, among stars of the same colour and brightness
(\OriN\ stars, \OriNd\ with strong discs), the stars with discs live in sparser
surroundings. The odds of a disc fall by a factor \OriOR\ per unit $\Lam^*$, a
factor two in relative density ([\BlkOriOnelo, \BlkOriOnehi] from sky blocks;
permutation $p = \OriP$): in the sparsest fifth of the stars \FigOriLo\% have a
strong disc, in the densest fifth \FigOriHi\%, against \FigOriExp\% expected
without an effect. The measurement does not produce this. Discs injected into
the photometry are recovered equally at all densities, and the effect survives
blending, the nebular background, extinction, parallax noise, ages as strata,
the present FUV field and every neighbour scale (Appendices~\ref{app:robust}
and~\ref{app:checks}).

\subsection{A contrast between subgroups}\label{sec:indep}
The association is not what it first seems. With the subgroups of
\citet{kounkel2018} as the grouping, in a test fixed in advance, it nearly
vanishes: over all \KmAllN\ of their members the odds are \KmAllOR\
[\KmAllORlo, \KmAllORhi] per standard deviation of $\Lam^*$, and $\Lam^*$ no
longer improves held-out predictions ($\KmAllGain \pm \KmAllGainSe$ nats). Most
of Orion's association between $\Lam^*$ and discs is a difference between subgroups, not
within them.

\subsection{Two populations}\label{sec:populations}
\begin{figure*}
\centering
\includegraphics[width=\textwidth]{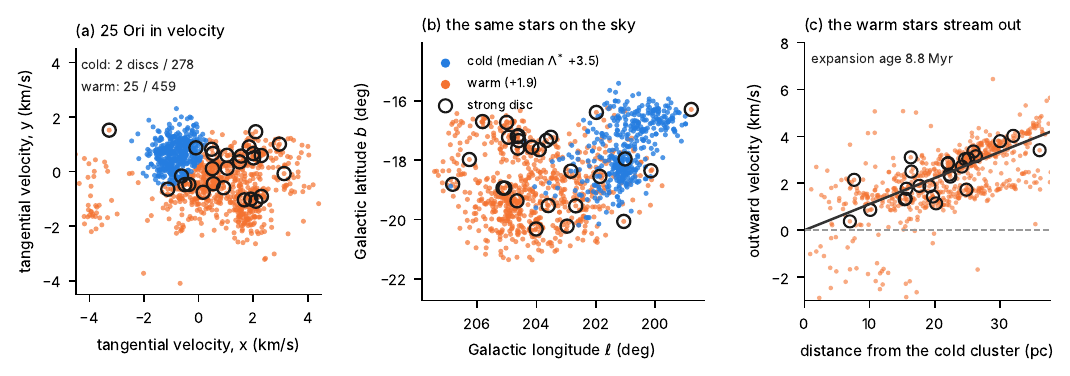}
\caption{The two kinematic populations of 25~Ori. (a) Tangential velocities
  of the group's members relative to its median, coloured by the velocity
  component they belong to (cold, blue; warmer, orange); black circles mark the
  strong discs among the test stars. (b) The same stars on the sky. The cold
  population is the compact 25~Ori cluster: denser, older, and with
  \VcTwfColdD\ discs among \VcTwfColdN\ test stars. (c) The warm stars relative
  to the cold cluster: outward velocity against distance, with the expansion
  that fits it (\ExAge~Myr, line).}
\label{fig:populations}
\end{figure*}

What separates the subgroups is their history (Fig.~\ref{fig:populations}). In
25~Ori and in the ONC the dense parts are kinematically cold populations, cold
also in radial velocity, older by their surface gravities and lithium, and
nearly without discs: \VcTwfColdD\ strong discs among \VcTwfColdN\ test stars in
the cold core of 25~Ori, against \VcTwfWarmD\ among \VcTwfWarmN\ in the warmer
population around it. That warm population is younger, about \AgTwfTWarm~Myr
against \AgTwfTCold~Myr, and moves away from the cold cluster with an expansion
age of \ExAge~Myr. Its age alone predicts \AgTwfPredLo--\AgTwfPredHi\ times
more discs than in the core, consistent with the \AgTwfObs\ [\AgTwfObsLo,
\AgTwfObsHi] observed, and in the ONC \AgOncPredLo--\AgOncPredHi\ times
against \AgOncObs\ [\AgOncObsLo, \AgOncObsHi]. The data show two populations of
different ages, not how they formed: a second generation formed from gas pushed
out by the first is one possibility, populations formed independently and now
superposed are another. Either way the age
structure is layered rather than smooth, and that is why it marks the discs so
strongly: a smooth age gradient of the measured size would account for only
about \CombShare\% of the association (Appendix~\ref{app:orion}).

\section{Which quantity predicts the discs?}\label{sec:predict}

\begin{figure*}
\centering
\includegraphics[width=\textwidth]{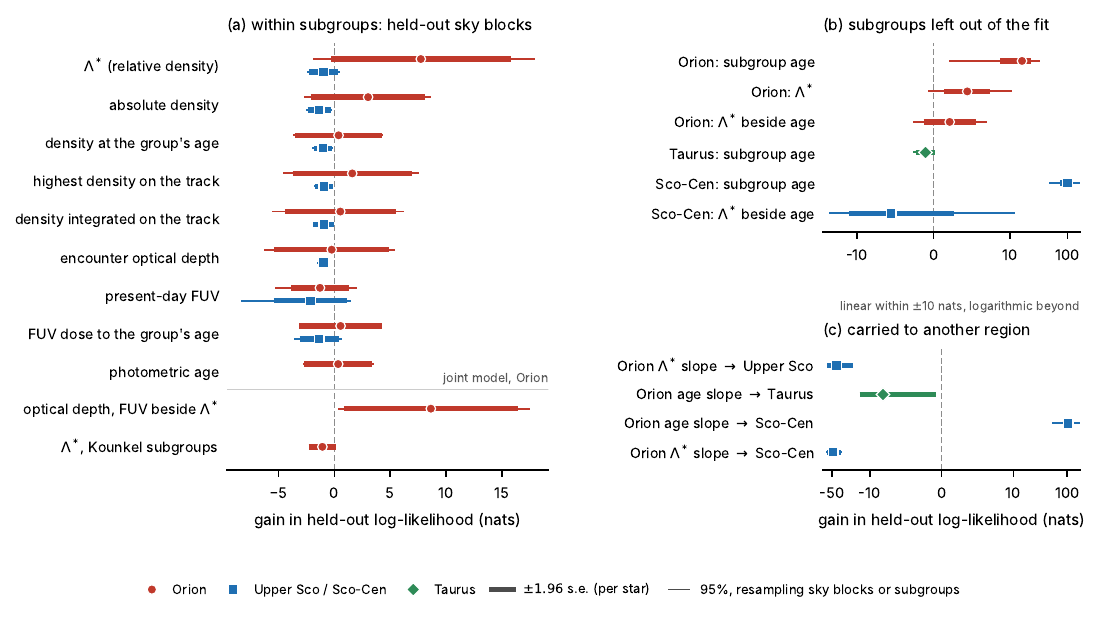}
\caption{Which quantity predicts the discs? Gain in held-out log-likelihood
  (nats) from adding each quantity to the same model without it; positive
  means better predictions. (a) Within known subgroups, over held-out 1-degree
  sky blocks: the quantities of Table~\ref{tab:predictors} in Orion and Upper
  Scorpius; the encounter optical depth and FUV dose beside $\Lam^*$ in the
  joint model; and $\Lam^*$ with the subgroups of \citet{kounkel2018} as the
  grouping, over all their members. (b) For subgroups left out of the fit,
  none of whose disc labels is used: the subgroup age and $\Lam^*$ in Orion
  (Kounkel's subgroups), the subgroup age in Taurus, and the subgroup age and
  $\Lam^*$ beside it in Sco-Cen. (c) Orion's slopes applied as fixed terms in
  another region, the other terms refitted there. Thick bars: $\pm 1.96$ standard errors from the per-star
  differences; thin bars: 95\% intervals from resampling the sky blocks or the
  subgroups. In (b) and (c) the scale is linear within $\pm 10$ nats and
  logarithmic beyond.}
\label{fig:scoreboard}
\end{figure*}

Fig.~\ref{fig:scoreboard} puts every quantity on the same footing (the odds are
in Table~\ref{tab:predictors}). Within Orion's groups, over held-out sky blocks, only $\Lam^*$
improves the predictions, by $\PrOriLamCv \pm \PrOriLamCvSe$ nats, and
resampling the blocks gives an interval that includes zero
([$\PrOriLamCvBlo$, $\PrOriLamCvBhi$]). The absolute density does not help, and
neither do the quantities that would carry an environmental effect: the density
at the group's age, the highest density along the track, the density integrated
along it, the expected number of close encounters and the FUV dose. Where they
lean at all, they lean towards more discs, not fewer; fitted beside $\Lam^*$,
the encounter optical depth gains with the wrong sign for encounters (odds
\UmFTau\ per standard deviation; Appendix~\ref{app:predict}).

The decisive comparison is for subgroups left out of the fit, whose disc
fractions must be predicted before any of their discs are counted. Here the
published ages of Kounkel's subgroups do the work: they improve the predictions
by $\UmAgeLoso \pm \UmAgeLosoSe$ nats (odds \UmAgeTwo\ [\UmAgeTwolo,
\UmAgeTwohi] per factor two in age). The evidence rests on the \AgNg\
subgroups, not on the stars: resampling the subgroups gives [$\UmAgeLosoLo$,
$\UmAgeLosoHi$] nats, and only \AgPermNge\ of \AgPermN\ random reassignments of
the ages among them do as well ($p = \AgPermP$).
$\Lam^*$ in place of the age gains $\AgLamLoso \pm \AgLamLosoSe$, and beside it
$\UmKLamLoso \pm \UmKLamLosoSe$. Much of the gain comes from three older
subgroups of 25~Ori/OB1a, but it stays between $\AgJkMin$ and
$\AgJkMax$ nats with any one of them removed, and holds with ages from the
Hertzsprung--Russell diagram instead (Appendix~\ref{app:predict}).

\section{Three regions, one relation}\label{sec:regions}

If the Orion pattern is an environmental effect, it should appear wherever the
environment is similar; if it records the ages of the populations, it should
change with them. Taurus and Sco-Cen, independent of Orion and of each other,
decide between the two; Upper Scorpius, part of Sco-Cen, checks it with a
deeper census.

\paragraph{Taurus.}\label{sec:taurus} Taurus turns the Orion situation around.
It has no massive stars and densities far too low for encounters, and its
clustered groups near the clouds are younger than its distributed population
\citep{krolikowski2021}: $\Lam^*$ tracks youth (Spearman $\TaRho$ with the
subgroup age). Age alone therefore predicts more discs at high $\Lam^*$ (\TaPred\
per standard deviation, in a test fixed in advance), and that is the direction
observed, though not significantly (\TaOR\ [\TaORlo, \TaORhi]; \TaN\ stars).
Taurus's own subgroup ages do not predict the disc fractions of unseen subgroups,
but this test is weak: it would detect a relation as steep as Orion's in only
\PwTaTwo\% of simulations. The informative test is the transfer. Orion's age
slope, transferred, makes the predictions worse ($\TaTr \pm \TaTrSe$ nats),
as happens in only \PwTaThree\% of simulations in which it holds, but in
\PwTaThreeHalf\% if the true relation is half as steep. Taurus excludes Orion's
relation at full strength, not a weaker one: its own slope is $\RfTauFrac$
[$\RfTauFracLo$, $\RfTauFracHi$] times Orion's, so it allows at most about half
of Orion's change per factor of age.

\paragraph{Sco-Cen.}\label{sec:scocen} The whole of Sco-Cen offers many more
subgroups. Its \ScNg\ SigMA groups with at least ten usable stars have ages of
\ScAgeMin--\ScAgeMax~Myr, the range over which disc fractions fall fastest, and
one uniform census (\ScN\ stars, \ScNd\ discs). As in Taurus, the dense parts are
the young ones (Spearman $\ScRho$). We fixed the tests before computing any disc
fraction by subgroup, after checking by simulation that the main test would
detect Orion's age relation in \ScPwFullTau--\ScPwFullOri\% of cases. The
central test is the transfer: Orion's age slope, transferred, improves the
predictions of the disc fractions of subgroups left out of the fit by $\ScTwo
\pm \ScTwoSe$ nats, and Sco-Cen's own relation (odds \ScAgeTwo\ [\ScAgeTwolo,
\ScAgeTwohi] per factor two in age) agrees with Orion's (\UmAgeTwo). Fitted
within Sco-Cen, the ages improve them by $\ScOne \pm \ScOneSe$ nats: the disc
fraction falls from \ScFracYoung\% in subgroups younger than 5~Myr to
\ScFracMid\% at 5--8~Myr and \ScFracOld\% beyond. These gains are summed over \ScN\ stars,
but the independent units are the \ScNg\ subgroups: the transfer improves the
predictions for \ScTwoBetter\ of them, no subgroup contributes more than
\ScTwoMaxG\ nats, resampling the subgroups gives [$\ScTwoLo$, $\ScTwoHi$] nats,
and reassigning the ages among them gives at most $\ScOnePermMax$ nats in
\ScOnePermN\ trials, against $\ScOne$ observed ($p = \ScOneP$). The transfer
gains $\ScAgeAltMin$ to $\ScAgeAltMax$ nats with each of the four age estimates
of \citet{ratzenbock2023b}, which differ systematically, and
$\PhUnSteep$ and $\PhUnShallow$ with Orion's coefficient at either end of its
interval. It rests most on the youngest subgroups: without the five embedded
ones it falls to $\ScEmbTwo$ [$\ScEmbTwoLo$, $\ScEmbTwoHi$] nats. $\Lam^*$ adds
nothing beyond the age ($\ScThree \pm \ScThreeSe$ nats), Orion's $\Lam^*$
slope makes the predictions worse ($\ScFive \pm \ScFiveSe$), and discs are
commoner, not rarer, where $\Lam^*$ is high: \ScSixOR\ [\ScSixORlo, \ScSixORhi]
per standard deviation.

\paragraph{Upper Scorpius.} Upper Scorpius is the youngest part of Sco-Cen, not
an independent region: its nine subgroups hold \OvUsPct\% of the Sco-Cen
stars above and \OvUsDiscPct\% of the discs. Without them, in a check made
afterwards, Orion's slope still gains $\PhWoTwo \pm \PhWoTwoSe$ nats over the
other \PhWoNg\ subgroups ([$\PhWoTwoLo$, $\PhWoTwoHi$]; better in
\PhWoTwoBetter\ of them), and the age relation fitted within them gains
$\PhWoOne \pm \PhWoOneSe$ ($p = \PhWoOneP$; Table~\ref{tab:scocen}). Its deeper
census (\citealt{luhman2020}; \USN\ stars, \USNd\ discs, about half of them
also in the Sco-Cen sample) counts every kind of disc. There density and age
are barely related. The ages of its six subgroups, which span only 3--6~Myr, do
not predict unseen subgroups ($\RfUsAge \pm \RfUsAgeSe$ nats; permutation $p =
\UscPermP$; odds \RfUsAgeTwo\ [\RfUsAgeTwoLo, \RfUsAgeTwoHi] per factor two in
age), and discs depend neither on $\Lam^*$ (\USOR\ [\USORlo, \USORhi] per
unit; an effect of Orion's size would have been detected in \PwUsOri\% of
simulations, Appendix~\ref{app:power}) nor on any environmental quantity: per standard deviation, the odds are \PrUscAgeOR\ for the density at
the group's age, \PrUscPeakOR\ for the highest along the track, \PrUscIntOR\
integrated along it, \PrUscTauOR\ for the encounter optical depth, and
\PrUscFuvNowOR\ and \PrUscFuvDoseOR\ for the present FUV and its dose, all with
intervals containing one (Table~\ref{tab:predictors}). Orion's $\Lam^*$ slope,
transferred, makes the predictions worse by $\UmTrLam \pm \UmTrLamSe$ nats.

\begin{table}
\centering
\caption{Held-out gains (nats) for unseen Sco-Cen subgroups, with 95\%
  intervals over subgroups: age relation fitted in the sample (permutation $p
  = \ScOneP$; \PhWoOneP\ without Upper Sco), Orion's slope fixed, or averaged
  over its uncertainty.}
\label{tab:scocen}
\setlength{\tabcolsep}{3pt}
\begin{tabular}{lcccc}
\hline
sample & $N_\mathrm{g}$ & fitted & Orion's slope & averaged \\
\hline
all$^a$ & \ScNg & $\ScOne$ & $\ScTwo$ & $\PhUnAvg$ \\
 & & [$\ScOneLo$, $\ScOneHi$] & [$\ScTwoLo$, $\ScTwoHi$] & [$\PhUnAvgLo$, $\PhUnAvgHi$] \\
no Upper Sco$^b$ & \PhWoNg & $\PhWoOne$ & $\PhWoTwo$ & $\PhWoUnAvg$ \\
 & & [$\PhWoOneLo$, $\PhWoOneHi$] & [$\PhWoTwoLo$, $\PhWoTwoHi$] & [$\PhWoUnAvgLo$, $\PhWoUnAvgHi$] \\
Upper Sco$^b$ & \PhUsNg & $\PhUsOne$ & $\PhUsTwo$ & --- \\
 & & [$\PhUsOneLo$, $\PhUsOneHi$] & [$\PhUsTwoLo$, $\PhUsTwoHi$] & \\
\hline
\end{tabular}

\smallskip
\raggedright
$^a$ Fixed in advance. $^b$ Made afterwards.
\end{table}

\paragraph{One relation.} Figure~\ref{fig:reversal} brings the regions
together. The association between $\Lam^*$ and discs reverses sign between Orion and
Sco-Cen, and in every region it falls on the side predicted by the subgroup
ages, given how age changes with density there and the age relation found in
Orion. Its size agrees with that prediction in Upper Scorpius (\SyUscOR\ observed,
\SyUscPred\ predicted) and Taurus (\SyTaOR\ against \SyTaPred). In Orion (\SyOriOR\
against \SyOriPred) and Sco-Cen (\SyScOR\ against \SyScPred) it is steeper than the
subgroup ages alone predict, as it would be if age also varies within subgroups;
in Orion the cold, old cores show that directly, and in Sco-Cen it would explain
the association within subgroups (\ScWithinOR\ [\ScWithinORlo, \ScWithinORhi]), which
we had seen before and therefore report without testing. That Orion's age
relation is right for Sco-Cen but too steep for Taurus is what an exponential
decline of the disc fraction with age implies: the decline per factor of age
steepens as a population ages \citep{mamajek2009}, and the Taurus subgroups with
disc classes are only \TaAgeLo--\TaAgeTestHi~Myr old. A joint model of the
three independent regions (\RfJNg\ subgroups; made afterwards,
Appendix~\ref{app:regions}), with an intercept for each region that absorbs the
difference between Taurus's census of all discs and the strong-inner-disc
censuses of Orion and Sco-Cen, bears this out: one exponential decline, with an
e-folding time of \RfTauMyr\ [\RfTauLo, \RfTauHi]~Myr, close to the 2.5~Myr of
\citet{mamajek2009}, predicts unseen subgroups ($\RfJTone$ [$\RfJToneLo$,
$\RfJToneHi$] nats over no age) as well as a separate rate for each region
($\RfJTthreeT$ more), and unlike one slope in log age it does not degrade
Taurus ($\RfJTvLTau$ [$\RfJTvLTauLo$, $\RfJTvLTauHi$] nats better there).

\section{Is there room for the environment?}\label{sec:environment}

\paragraph{Encounters today.} Close encounters need densities near
$10^4$~stars~pc$^{-3}$ to truncate discs \citep{winter2018}. Orion's test stars
are far below that: even the upper bound on their density, from separations on
the sky with a generous correction for faint and missing members, has a median
of \AdMed\ and a maximum of \AdMax~pc$^{-3}$. Had today's density held for each
group's whole age, an encounter closer than \EncB~au would have reached \EncP\%
of the stars in the densest fifth.

\begin{figure*}
\centering
\includegraphics[width=0.8\textwidth]{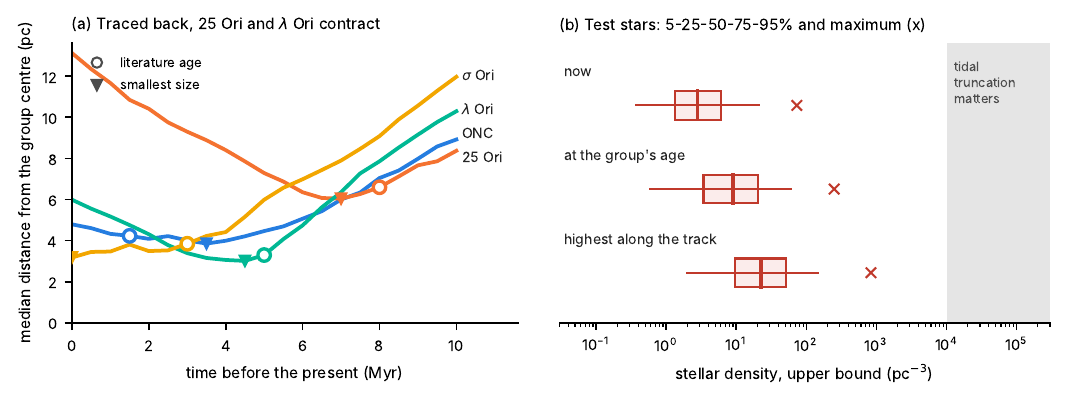}
\caption{The Orion groups traced back with DR4 proper motions. (a) Median
  distance of each group's members from its centre on the sky against time
  before the present; circles mark the literature ages, triangles the smallest
  size. (b) Densities of the test stars today, at their group's age and at their
  highest along the track (upper bound, completeness factor \AdComp): boxes
  25th--75th, whiskers 5th--95th percentile, crosses the maximum. Tidal
  truncation matters in the shaded region \citep{winter2018}.}
\label{fig:traceback}
\end{figure*}

\paragraph{Encounters in the past.}\label{sec:past} Associations expand, so we
followed the \TbN\ Orion stars back along straight lines with their DR4 proper
motions (Fig.~\ref{fig:traceback}). 25~Ori and $\lambda$~Ori contract to their
smallest sizes close to their ages, but no star ever exceeds
\TbPeakMax~pc$^{-3}$, and the expected fraction with an encounter within
\EncB~au is at most \TbPEncMax\% for any star and \TbPEncTop\% on average in the
densest fifth. Stars that were denser in the past have more discs, not fewer, and
in Upper Scorpius, where the tracks can be followed in three dimensions, the
density integrated along them predicts nothing (\ScoExpOR\ [\ScoExpORlo,
\ScoExpORhi] per standard deviation, fixed in advance). Integrating the orbits
in the Galactic potential instead changes none of this
(Appendix~\ref{app:orion}).

\paragraph{The embedded phase.} No traceback reaches the time before the gas was
expelled. If each group began as a compact cluster with a half-mass radius of
0.3~pc, encounters within \EncB~au would have reached
\CkEmbThreeLo--\CkEmbThreeHi\% of its stars in a million years (for 0.1~pc
\CkEmbOneLo--\CkEmbOneHi\%, for 1~pc under \CkEmbBig\%), and in $N$-body
models of massive clusters the densest have nearly all their disc-truncating
encounters in that phase \citep{vincke2016}. The 0.3~pc case is as large as the
difference between the cold core of 25~Ori (\VcTwfColdF\% with discs) and its
warmer population (\VcTwfWarmF\%). Truncation at 100~au need not remove the
inner disc that WISE sees, so this is an upper limit for the loss of a strong
excess, but encounters at birth cannot be excluded.

\paragraph{Ultraviolet light.} Most stars in our samples see weak FUV fields
(median \FuvMed~$G_0$ in Orion, \FuvAbove\% above 100~$G_0$). Neither the
present field nor the dose along the tracks predicts disc loss, in Orion or, in
a test fixed in advance, in Upper Scorpius (\UfDoseOR\ [\UfDoseORlo,
\UfDoseORhi]); in Orion the FUV goes with more discs, as expected if the youngest
stars sit near the O stars. This does not contradict the disc-mass studies. External
photoevaporation erodes the outer disc first, even at 10~$G_0$ around low-mass
stars \citep{haworth2018}, and median dust masses in Orion~A fall between 1 and
100~$G_0$ \citep{vanterwisga2023}, whereas the W1$-$W2 excess comes from the
inner disc, which survives until the whole disc is dispersed, as happens within
about 0.5~pc of the O stars of Cygnus~OB2 \citep{guarcello2023}. Our null limits
the dispersal of whole discs, not the loss of outer-disc mass.

\paragraph{What remains.} Within Orion's warmer kinematic components a weaker
association is marginal, in a test made afterwards. With the measure used
throughout, the odds per unit $\Lam^*$ with a 1-degree sky-block interval, it is
\RfResOR\ [\RfResBlkLo, \RfResBlkHi] ($p = \RfResBlkP$; other measures in
Appendix~\ref{app:orion}). It comes from $\lambda$~Ori: without it the odds
are \RfNoLamOR\ [\RfNoLamLo, \RfNoLamHi] ($p = \RfNoLamP$), in $\lambda$~Ori
alone \RfLamOnlyOR\ [\RfLamOnlyLo, \RfLamOnlyHi] (\RfLamOnlyNd\ discs). There
$\Lam^*$ follows the distance from the O star $\lambda$~Ori~A (Spearman
$\InvLamRho$), so that density and proximity cannot be told apart, and a
supernova went off about a million years ago \citep{dolan2001}. Age structure
within the warm components, as measured by surface gravities, photometry and
the Gaia-ESO gravity index, could produce \RfAgeShare\% [$\RfAgeShareLo$,
$\RfAgeShareHi$]\% of it (Appendix~\ref{app:orion}). We do not count it as evidence
of an environmental effect: it rests on one group, where proximity to a massive
star, a recent supernova, initial disc conditions and the restriction to strong
discs are all possible causes.

\section{What it means}\label{sec:discussion}

\paragraph{Disc maps are age maps.} Because the disc fraction falls roughly
exponentially with age, with one e-folding time of about \RfTauMyr~Myr in all
three regions, a difference of a few million years between overlapping
populations changes the disc fraction by large factors, and a layered population
history leaves a strong spatial pattern. A map of disc fractions is in this
sense a coarse age map, sensitive enough to pick out a younger population around
an older cluster, as in 25~Ori.

\paragraph{What the density contrast measures.} If $\Lam^*$ measured the
exposure of discs to their neighbours, densities within fixed physical radii
should carry the same signal. In Orion they do not: sky densities within 0.5
and 2~pc give odds of \InvSkyHalf\ and \InvSkyTwo\ per standard deviation,
both consistent with one, whereas the
distance of a star from the centre of its velocity population does almost as
well as $\Lam^*$ (\InvCentre\ [\InvCentrelo, \InvCentrehi] per standard
deviation farther out, against \InvLamSd\ [\InvLamSdlo, \InvLamSdhi] per
standard deviation of $\Lam^*$). In held-out predictions within group, colour
and brightness strata, $\Lam^*$ gains $\RfDcLam \pm \RfDcLamSe$ nats, the
distance alone $\RfDcDist$, the distance and a flag for the cold core together
$\RfDcDistCold$, and $\Lam^*$ beside the distance only $\RfDcLamUnique$: the
distance carries \RfDcDistShare\% of what $\Lam^*$ predicts, and within
velocity components $\Lam^*$ adds nothing beyond it ($\RfDcCompUnique$). A
core/halo description, the distance together with the cold-core flag, predicts
at least as well as $\Lam^*$ ($\RfDcDistCold$ against $\RfDcLam$ nats): the
core/halo reading is not only plausible but quantitatively dominant. Because it
compares each star with its own
surroundings at the most significant scale, $\Lam^*$ marks where a star sits in
the structure of its group, in a core or in the halo around it, more than how
crowded its neighbourhood is. That is how a density statistic can predict discs
without measuring anything that removes them: in a layered association, core
and halo are populations of different ages.

\paragraph{Why the sign changes.} Whether the dense parts of a region have more
or fewer discs depends on what the dense parts are. In Orion they are compact,
kinematically cold remnants of older clusters, which have expanded least, while
the younger stars around them are more dispersed. In Sco-Cen and Taurus they are
the youngest groups, still close to the clouds that formed them, such as
$\rho$~Oph, Lupus, Chamaeleon and Corona Australis in Sco-Cen and L1495 in
Taurus. The same physics of disc dispersal then
produces opposite correlations with density.

\paragraph{What the environment can still do.} After the gas is expelled, the
densities we reconstruct in Orion and Upper Scorpius are too low for encounters
to remove discs, and their FUV fields too weak to disperse whole discs
quickly. An environmental
effect on disc occurrence would therefore have to act in the embedded phase, or show up in
the masses and sizes of discs rather than in whether they exist. Both are
consistent with the millimetre surveys that find disc masses lower near O stars
\citep{ansdell2017,eisner2018,vanterwisga2023} and with $N$-body models in which
encounters are concentrated before gas expulsion \citep{vincke2016}. Millimetre
observations of the dense and sparse parts of 25~Ori at fixed age would test
whether the residual association within Orion's populations extends to
disc masses.

\paragraph{The same trap for planets.} The debate over whether stellar
clustering shapes planetary systems has run into the same problem: the hosts in
dense phase-space regions may simply be younger \citep{winter2020,mustill2021}.
Our results show the same trap one stage earlier, in the discs themselves.

\paragraph{Limits.} The WISE census sees strong inner discs; the total disc
fraction, including weak and evolved discs, could behave differently, although
the deeper censuses used in Upper Scorpius and Taurus lead to the same
conclusions. The
subgroup ages are photometric, include disc-bearing stars and are not on one
scale across regions; they show that the populations differ in age, not how
they formed. Orion's age relation rests on
\AgNg\ subgroups, and the 95\% interval of its odds per factor two in age is
[\UmAgeTwolo, \UmAgeTwohi]. \textit{Gaia}
misses the most embedded members. Several analyses were made after the tests;
they are labelled as such, and the conclusions rest on those fixed in advance.

\section{Conclusions}

\begin{enumerate}
\item The age dependence of disc fraction measured in Orion, transferred to
      Sco-Cen with its slope fixed in a test specified in advance, improves the
      predictions for \ScTwoBetter\ of its \ScNg\ subgroups, and, in a check
      made afterwards that excludes Upper Scorpius, for \PhWoTwoBetter\ of the
      remaining \PhWoNg; Orion's slope in the relative density $\Lam^*$ makes
      them worse. In Taurus,
      whose tested subgroups are younger, Orion's age slope is too steep.
\item The correlation between disc occurrence and $\Lam^*$, a star's density
      relative to its surroundings, reverses sign between regions: discs are
      rarer where $\Lam^*$ is high in Orion (\OriOR\ per factor two in relative
      density) and commoner in Sco-Cen (\ScSixOR\ per standard deviation). In every region the sign follows the age structure of the
      subgroups.
\item Published subgroup ages, through their relative values within each
      region, predict the disc fractions of subgroups left out of the fit in
      Orion ($p = \AgPermP$, \AgNg\ subgroups) and Sco-Cen ($p = \ScOneP$);
      $\Lam^*$ adds no significant predictive power beyond age.
\item In Orion, encounters within 100~au have reached fewer than 1\% of the
      stars since the groups began to expand, and in Orion and Upper Scorpius,
      where the histories can be reconstructed, neither past stellar densities,
      encounter rates nor FUV doses predict disc loss. This does not exclude
      processing during the embedded phase or effects on disc properties other
      than inner-disc survival.
\item $\Lam^*$ marks a star's place in its group, core or halo, more than
      the absolute density of its surroundings or its exposure to neighbours: a
      core/halo description predicts discs at least as well. A residual association within Orion's
      populations is marginal, depends on the test statistic and remains
      unresolved.
\end{enumerate}

More broadly, present-day spatial structure can retain the age structure of the
populations that make up a region, so a correlation between local environment
and an evolutionary observable need not reflect what the current environment
does. In the regions examined here, the age dependence of disc occurrence
transfers between regions where the dependence on relative stellar density does
not. Environmental correlations should therefore be tested against explanations
based on population age, and for predictive power in independent regions,
before they are read as evidence of environmental processing. Such tests do not
rule out environmental effects; they show which parts of a trend can be
attributed to them.

\section*{Data availability}
The analysis code is in \url{https://github.com/jesusjuansalgado/lodestar};
\texttt{docs/disc\_environment.md} lists the scripts of this paper and how to
run them. The numbers in
the text are written by \texttt{scripts/disc\_paper\_numbers.py} to
\texttt{data/numbers\_disc.tex} in that repository, and the script also checks
\NClaims\ statements the text makes against the result files. The version used
for this paper will be archived with a DOI on Zenodo on acceptance.

\section*{Acknowledgements}
This work made use of data from the European Space Agency mission {\it Gaia},
the Wide-field Infrared Survey Explorer, APOGEE-2, GALAH, LAMOST and the Gaia-ESO Survey
(based on data products from observations made with ESO Telescopes at the La
Silla Paranal Observatory under programme 188.B-3002), and of the VizieR
service. The sky images in Fig.~\ref{fig:regions} are DSS2 colour images,
coloured and tiled by the CDS, Strasbourg, and obtained through its hips2fits
service. The Digitized Sky Surveys were produced at the Space Telescope Science
Institute under U.S. Government grant NAG W-2166. The images of these surveys
are based on photographic data obtained using the Oschin Schmidt Telescope on
Palomar Mountain and the UK Schmidt Telescope. The plates were processed into
the present compressed digital form with the permission of these institutions.
The Second Palomar Observatory Sky Survey (POSS-II) was made by the California
Institute of Technology with funds from the National Science Foundation, the
National Geographic Society, the Sloan Foundation, the Samuel Oschin Foundation,
and the Eastman Kodak Corporation. The Oschin Schmidt Telescope is operated by
the California Institute of Technology and Palomar Observatory. The UK Schmidt
Telescope was operated by the Royal Observatory Edinburgh, with funding from the
UK Science and Engineering Research Council (later the UK Particle Physics and
Astronomy Research Council), until 1988 June, and thereafter by the
Anglo-Australian Observatory.

\section*{Use of AI tools}
Claude Code (Anthropic) was used to write analysis code, prepare figures and
draft the text. The author conceived and directed the study, made the
scientific decisions, checked the results, directed the revision of the
manuscript and is responsible for its content.

\begin{appendix}

\section{Robustness of the Orion association}\label{app:robust}
Each check repeats the primary test with an added stratum, a restricted sample
or an added covariate.

\paragraph{Gaia DR4 indicators.} Against the infrared classes of
\citet{luhman2020}, the DR4 ``fluctuating accretion'' class has a precision of
\ValFAPrec\ and a recall of \ValFARec, the YSO tables carry no information
(precision \ValVYPrec\ against a base rate of \ValBase), the T~Tauri
emission-line class finds only \ValTTRec\ of the discs, and the best continuous
measure, the variability amplitude, reaches an AUC of \ValAmpAUC.

\paragraph{Distances and projection.} With $\Lam^*$ averaged over \NDraws\
resamplings of the parallaxes the Orion odds are \OriMedOR\ [\OriMedORlo,
\OriMedORhi]. A contrast measured on the sky alone adds nothing beside $\Lam^*$
(coefficient \PrJointCoef\,$\pm$\,\PrJointSe), and stars with discs have the
parallax errors and RUWE of discless stars.

\paragraph{The census.} Blended stars are flagged more often (\BlScoBl\%
against \BlScoIso\% in Sco-Cen) but are no commoner in overdensities, and the
primary test excludes them. The nebular background does not lower the
sensitivity where Orion is dense (with a background stratum, \BgOR\ [\BgORlo,
\BgORhi]), and on lines of sight with $A_0 \le 1$, where no cloud can hide
stars, the odds are \ExtOR\ [\ExtORlo, \ExtORhi].

\paragraph{Age and radiation.} With a photometric age as a stratum the odds are
\AgSOR\ [\AgSORlo, \AgSORhi]. APOGEE surface gravities \citep{kounkel2018} show
that the denser parts of each group are older (Spearman \LgRho), as does CIDA
lithium \citep{briceno2019}, yet in the APOGEE subsample the gravity leaves the
odds at \LgWith, and at \SxOR\ [\SxLo, \SxHi] after correcting for its errors
\citep{cook1994}. With the present FUV flux from \FuvHot\ DR4 hot stars and
\FuvLit\ bright O stars \citep{martins2005} in the model, the odds are \FuvJL\
[\FuvJLlo, \FuvJLhi], and the FUV goes with more discs.

\paragraph{Scale and Sco-Cen.} Within sky cells inside the groups the odds are
\ScOneOR, \ScTwoOR, \ScFourOR\ and \ScEightOR\ for cells of 1, 2, 4 and 8
degrees. In Sco-Cen the W1$-$W2 flag gives an
effect of the opposite sign (\ScoWallOR\ [\ScoWallORlo, \ScoWallORhi]), seen
before the Sco-Cen tests were fixed (Sect.~\ref{sec:regions}).

\section{The census and the statistics}\label{app:checks}
\begin{figure*}
\centering
\includegraphics[width=0.84\textwidth]{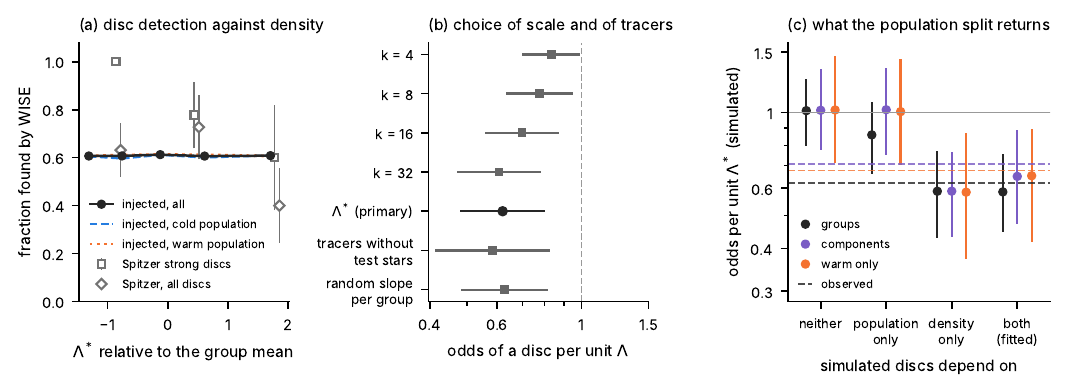}
\caption{Could the census, the density estimate or the population split
  manufacture the Orion effect? (a) The fraction of discs WISE finds, against
  $\Lam^*$ relative to the group mean: for disc excesses drawn from the
  Spitzer discs and injected into the photometry of every discless test star
  (lines; all stars, cold and warm populations), and for the stars with a
  Spitzer classification (points; strong discs and all discs). (b) The odds
  per unit density contrast at each fixed neighbour scale, for the primary
  $\Lam^*$, for $\Lam^*$ measured from tracers that exclude all test stars, and
  with a random slope per group. (c) Simulated odds (median and 95\% range of
  300 realisations) when discs depend on neither the population nor the
  density, on the cold/warm population only, on the density only, or on both
  as fitted, for the test on named groups, on velocity components, and on the
  warm components alone; dashed lines are the observed values.}
\label{fig:checks}
\end{figure*}
\paragraph{The census.} We added the W1$-$W2 excesses of \CkInjPool\ Spitzer
discs to the photometry of every discless test star, keeping its own offset from
the photosphere, and applied the same threshold. The injected discs are found in
the same fraction at low, middle and high $\Lam^*$ (\CkInjTa, \CkInjTb\ and
\CkInjTc) and in the cold and warm populations (Fig.~\ref{fig:checks}a).
Detection is set by the size of the excess, so thresholds from 3 to 8$\sigma$
leave the odds between \CkThrLo\ and \CkThrHi. The census is uniform for strong
discs but misses most weak and evolved ones.

\paragraph{The density estimate.} With the neighbour scale fixed instead of
selected the odds are \CkKFourOR, \CkKEightOR, \CkKSixteenOR\ and \CkKTtOR\ for
$k$ = 4, 8, 16 and 32 (Fig.~\ref{fig:checks}b), and with $\Lam^*$ measured from
tracers that exclude the test stars, \CkOosOR\ [\CkOosORlo, \CkOosORhi]. Sky
densities within fixed radii and the distance from the centre of a star's
velocity population are compared in Sect.~\ref{sec:discussion}.

\paragraph{Clustered stars and model form.} If the disc odds vary smoothly over
the sky, independently of $\Lam^*$, with a standard deviation of 0.5 in
log-odds, the permutation test, the model interval and the 1-degree block
bootstrap call the pattern significant in \CkSpaPermA, \CkSpaWaldA\ and
\CkSpaBlockA\% of realisations, and with 1.0 in \CkSpaPermB, \CkSpaWaldB\ and
\CkSpaBlockB\%; the block bootstrap is the least anti-conservative, and we use
it. A random slope per group pools the four groups to \CkReOR\ [\CkReORlo,
\CkReORhi] with no detectable heterogeneity, and neither quartiles nor a spline
improve on a line.

\paragraph{The population split.} In simulations where discs depend on the
population only, the test on named groups returns \CkPnPopG\ [\CkPnPopGlo,
\CkPnPopGhi], about \CkPnPopShare\% of the observed log-odds, while if they
depend on $\Lam^*$ only, splitting by population changes nothing
(Fig.~\ref{fig:checks}c). With up to six components per group, kinematic splits
beyond the first remove no more than spatial ones.

\section{Orion in detail}\label{app:orion}
\paragraph{A smooth age gradient.} Combining the age gradients with $\Lam^*$ from
APOGEE gravities, photometry and the gravity index of the Gaia-ESO Survey
\citep{hourihane2023}, with an exponential decline of the disc fraction
($\tau = \AbTau$~Myr; \citealt{mamajek2009}), a smooth gradient would produce
\CombShare\% [\CombShareLo, \CombShareHi] of the association; to produce all of
it, stars would have to be \AbNeedPct\% older per unit $\Lam^*$.

\paragraph{Absolute densities.} The density within each star's \AdK th
neighbour, from separations on the sky (an upper bound) and multiplied by
\AdComp\ for faint and missing members, has a 99th percentile of \AdPNine\ and a
maximum of \AdMax~pc$^{-3}$; for the densest star to reach $10^4$~pc$^{-3}$ the
catalogue would have to miss \AdMiss\% of its neighbours. The association is as
strong in the sparsest groups ($\lambda$~Ori, \GLamOR; 25~Ori, \GTwfOR) as in
the densest (ONC, \GOncOR), and a model with the absolute density in place of
$\Lam^*$ fits worse.

\paragraph{The traceback.} The \TbN\ stars were followed back along straight lines
with their DR4 proper motions and each group's median APOGEE radial velocity,
and their densities measured on the sky. The median density is
\TbAgeMed~pc$^{-3}$ at the group's age and \TbPeakMed\ at its peak, against
\TbNowMed\ today. Integrating the orbits in the Galactic potential of
\citet{bovy2015} moves the stars by a median \LtRelOri~pc relative to their
groups and changes the odds by at most \LtMaxChange. The tracks cannot reach
the embedded phase (Sect.~\ref{sec:environment}).

\paragraph{The populations.} Gaussian mixtures in tangential velocity find in
25~Ori a cold component (\VcTwfColdW\% of the stars, dispersion
\VcTwfColdS~km~s$^{-1}$) and a warmer one (\VcTwfHotS~km~s$^{-1}$), and in the ONC
components of \VcOncColdS\ and \VcOncMidS~km~s$^{-1}$. The cold components are
colder also in radial velocity (\RvTwfColdSd\ against \RvTwfWarmSd~km~s$^{-1}$
in 25~Ori), older by log~$g$ (by \AgTwfDt\ and \AgOncDt~dex), and the compact
clusters of \citet{hunt2023} in 25~Ori contain \HrCoreD\ discs among \HrCoreN\
test stars. Separating the populations removes about \VcRemoved\% of the
association in log-odds. Within the warm components no age indicator finds a
gradient with $\Lam^*$, and gravities from GALAH, LAMOST, APOGEE DR17 and the
DR4 source table \citep{buder2025,cui2012,abdurrouf2022} leave the remaining
association in place (\SpWwDrOR\ to \SpWwDrORage\ with the DR4 gravity).

\paragraph{The residual association.} The paper's measure throughout is the
odds per unit $\Lam^*$ with a 1-degree sky-block interval (Sect.~\ref{sec:data},
Appendix~\ref{app:checks}); for the residual it gives \RfResOR\ [\RfResBlkLo,
\RfResBlkHi] ($p = \RfResBlkP$ from \RfResNboot\ resamples). The model interval,
which treats the stars as independent, is [\ResORlo, \ResORhi]. Permuting
$\Lam^*$ within strata gives $p = \RcPSlope$ with the odds as the statistic but
$p = \RcPMean$ with the difference in mean $\Lam^*$ between stars with and
without discs, which weights each stratum by its stars ($\RcDmStars$) rather
than its discs ($\RcDmDiscs$) and so leans on strata with one or two discs.
Smooth sky patterns unrelated to $\Lam^*$ pass such tests in
\CkSpaPermA--\CkSpaPermB\% of the simulations of Appendix~\ref{app:checks}.
Within the velocity components, the age gradients with $\Lam^*$, converted to
dex of age as in the previous paragraphs, are $\RfAgeLgDt \pm \RfAgeLgErr$
(log~$g$, \RfAgeLgN\ stars), $\RfAgePhDt \pm \RfAgePhErr$ (photometry,
\RfAgePhN) and $\RfAgeGamDt \pm \RfAgeGamErr$ (Gaia-ESO, \RfAgeGamN) per
unit $\Lam^*$; their mean, $\RfAgeDt \pm \RfAgeDtErr$, is \RfAgeNeedX\ times
smaller than the $\RfAgeNeed$ the residual would need with $\tau = \AbTau$~Myr,
hence the share
of \RfAgeShare\% [$\RfAgeShareLo$, $\RfAgeShareHi$]\% quoted in
Sect.~\ref{sec:environment}.

\section{The predictive comparison in detail}\label{app:predict}
\begin{table*}
\centering
\caption{Odds of a disc per standard
  deviation of each quantity within strata, with 95\% intervals, and the gain in
  held-out log-likelihood over the strata alone (nats, $\pm$ per-star standard
  errors; 20 repetitions of 10-fold cross-validation over 1-degree sky blocks),
  on the same stars: in Orion \PrOriN\ isolated test stars with
  \PrOriNd\ WISE strong discs, in Upper Sco \PrUscN\ stars with \PrUscNd\
  discs of \citet{luhman2020}. The absolute density in Orion is a lower bound; past and cumulative quantities
  follow straight-line tracks to the group's age, on the sky in Orion (upper
  bounds) and in three dimensions in Upper Sco. The photometric age is not
  usable in Upper Sco: there disc-bearing stars sit lower than discless ones of
  the same colour ($\Delta G = \PrUscOffset$~mag; Orion $\PrOriOffset$~mag), so the position
  measures the disc as well as the age (odds \PrUscPhAgeOR, the wrong sign).}
\label{tab:predictors}
\begin{tabular}{llcccc}
\hline
 & & \multicolumn{2}{c}{Orion} & \multicolumn{2}{c}{Upper Sco} \\
 & quantity & odds per sd & gain & odds per sd & gain \\
\hline
present & $\Lam^*$ (relative density) & \PrOriLamOR\ [\PrOriLamORlo, \PrOriLamORhi] & $\PrOriLamCv \pm \PrOriLamCvSe$ & \PrUscLamOR\ [\PrUscLamORlo, \PrUscLamORhi] & $\PrUscLamCv \pm \PrUscLamCvSe$ \\
 & absolute density (3D) & \PrOriNowOR\ [\PrOriNowORlo, \PrOriNowORhi] & $\PrOriNowCv \pm \PrOriNowCvSe$ & \PrUscNowOR\ [\PrUscNowORlo, \PrUscNowORhi] & $\PrUscNowCv \pm \PrUscNowCvSe$ \\
past & density at the group's age & \PrOriAgeOR\ [\PrOriAgeORlo, \PrOriAgeORhi] & $\PrOriAgeCv \pm \PrOriAgeCvSe$ & \PrUscAgeOR\ [\PrUscAgeORlo, \PrUscAgeORhi] & $\PrUscAgeCv \pm \PrUscAgeCvSe$ \\
 & highest density along the track & \PrOriPeakOR\ [\PrOriPeakORlo, \PrOriPeakORhi] & $\PrOriPeakCv \pm \PrOriPeakCvSe$ & \PrUscPeakOR\ [\PrUscPeakORlo, \PrUscPeakORhi] & $\PrUscPeakCv \pm \PrUscPeakCvSe$ \\
cumulative & density integrated along the track & \PrOriIntOR\ [\PrOriIntORlo, \PrOriIntORhi] & $\PrOriIntCv \pm \PrOriIntCvSe$ & \PrUscIntOR\ [\PrUscIntORlo, \PrUscIntORhi] & $\PrUscIntCv \pm \PrUscIntCvSe$ \\
 & encounter optical depth (100~au) & \PrOriTauOR\ [\PrOriTauORlo, \PrOriTauORhi] & $\PrOriTauCv \pm \PrOriTauCvSe$ & \PrUscTauOR\ [\PrUscTauORlo, \PrUscTauORhi] & $\PrUscTauCv \pm \PrUscTauCvSe$ \\
radiation & present-day FUV & \PrOriFuvNowOR\ [\PrOriFuvNowORlo, \PrOriFuvNowORhi] & $\PrOriFuvNowCv \pm \PrOriFuvNowCvSe$ & \PrUscFuvNowOR\ [\PrUscFuvNowORlo, \PrUscFuvNowORhi] & $\PrUscFuvNowCv \pm \PrUscFuvNowCvSe$ \\
 & FUV dose to the group's age & \PrOriFuvDoseOR\ [\PrOriFuvDoseORlo, \PrOriFuvDoseORhi] & $\PrOriFuvDoseCv \pm \PrOriFuvDoseCvSe$ & \PrUscFuvDoseOR\ [\PrUscFuvDoseORlo, \PrUscFuvDoseORhi] & $\PrUscFuvDoseCv \pm \PrUscFuvDoseCvSe$ \\
age & photometric age & \PrOriPhAgeOR\ [\PrOriPhAgeORlo, \PrOriPhAgeORhi] & $\PrOriPhAgeCv \pm \PrOriPhAgeCvSe$ & \multicolumn{2}{c}{not usable} \\
\hline
\end{tabular}
\end{table*}
The encounter optical depth is the expected number of passes within 100~au,
and the FUV is optically thin, from each region's hot stars. For the encounter
optical depth each star's relative speed is $\sqrt{6}\,\sigma$,
the root-mean-square relative speed of two stars drawn from isotropic Gaussian
velocities with the one-dimensional dispersion $\sigma$ of the tangential
velocities of its 16 nearest group members; radial velocities are not used.

The joint model, fixed in advance, is a hierarchical logistic regression with
random subgroup intercepts, the literature ages of the subgroups and colour
(and $G$ in Orion) for the stars, fitted to the stars of
Table~\ref{tab:predictors}, to the \UmNK\ of them in \UmNKg\ subgroups of
\citet{kounkel2018}, and to \UmNU\ Upper Scorpius stars. In Orion the encounter
optical depth adds to $\Lam^*$ over sky blocks ($\UmPOne \pm \UmPOneSe$ nats;
[$\UmPOneBlo$, $\UmPOneBhi$] resampling the blocks), with more discs at higher
optical depth; the gain comes from the density integrated along the tracks, not
from the encounter physics (with one relative speed for all stars,
$\TauConst \pm \TauConstSe$), and it disappears with Kounkel's subgroups. For
Kounkel's subgroups left out of the fit, the age predicts better in \AgBetter\
of \AgNg, and the gain is $\AgHr \pm \AgHrSe$ nats with ages from the HR diagram
instead. The ages of Orion's four named groups and of Upper Scorpius's six
subgroups, which span only 3--6~Myr, do not predict their disc fractions.

\section{Taurus and Sco-Cen in detail}\label{app:regions}
\paragraph{Taurus.} $\Lam^*$ uses a background of \TaKbg\ neighbours, so one unit is
not the same quantity as in Orion and the Taurus tests concern sign and
prediction. The disc census barely reaches the oldest subgroup, so the tested
ages span \TaAgeLo--\TaAgeTestHi~Myr. The RUWE cut removes \TaRuwe\% of the
members, mostly binaries; without it (a check made afterwards) the odds are
\TaROR\ [\TaRORlo, \TaRORhi] and Orion's age relation again makes the
predictions worse ($\TaRTr \pm \TaRTrSe$). Within subgroups the odds are \TaWOR\
[\TaWORlo, \TaWORhi], and on shuffled labels the T1 interval excludes 1 in
\TaCalOne\% of cases.

\paragraph{Sco-Cen.} The association of WISE discs with $\Lam^*$ within Sco-Cen's
groups had been seen before the test (Appendix~\ref{app:robust}), so the
comparison within subgroups is reported but not tested: \ScWithinOR\ [\ScWithinORlo,
\ScWithinORhi], with a held-out gain of $\ScWithinCv \pm \ScWithinCvSe$ nats. In
the fixed secondary tests (other age estimates, at least twenty stars per
subgroup, all classifiable stars, no embedded subgroups) the age gains are
\ScSecMin\ to \ScSecMax\ nats; on shuffled labels the tests declared a result
in at most \ScDryMax\% of cases.

\paragraph{Sco-Cen without Upper Scorpius.} In this check (Table~\ref{tab:scocen}),
$\Lam^*$ adds nothing beyond age ($\PhWoThree \pm \PhWoThreeSe$), Orion's
$\Lam^*$ slope makes the predictions worse ($\PhWoFive \pm \PhWoFiveSe$), the
sign test gives \PhWoSixOR\ [\PhWoSixORlo, \PhWoSixORhi], and the transfer gains
$\PhWoAgeMin$ to $\PhWoAgeMax$ nats with the four age estimates. With Orion's
slope at the ends of its 95\% interval (odds \PhOriTwoLo\ and \PhOriTwoHi\ per
factor two in age) the full-sample transfer gains $\PhUnSteep$ and
$\PhUnShallow$ nats.

\paragraph{The joint model.} Made after the tests, it fits Orion (Kounkel's
subgroups), Sco-Cen and Taurus together (\RfJN\ stars in \RfJNg\ subgroups) with
the hierarchical model of Sect.~\ref{sec:data}, an intercept and colour (and $G$)
terms for each region, and ages centred on each region's mean. Over subgroups
left out of the fit, one slope in log age gains $\RfJLone$ [$\RfJLoneLo$,
$\RfJLoneHi$] nats over no age, but $\RfJLoneTau$ [$\RfJLoneTauLo$,
$\RfJLoneTauHi$] in Taurus; a slope for each region adds $\RfJLthreeL$
[$\RfJLthreeLLo$, $\RfJLthreeLHi$]. One slope in age in Myr, an exponential
decline with one e-folding time, gains $\RfJTone$ [$\RfJToneLo$, $\RfJToneHi$]
(Orion $\RfJToneOri$, Sco-Cen $\RfJToneSc$, Taurus $\RfJToneTau$), and a rate for
each region adds $\RfJTthreeT$ [$\RfJTthreeTLo$, $\RfJTthreeTHi$]. Taurus's census
counts all discs, full, transitional and evolved, and those of Orion and
Sco-Cen strong inner discs; the region intercepts absorb this difference in the
overall disc fraction, though not any difference in how the two kinds of disc
decline with age.

\section{Power and permutation checks}\label{app:power}
These checks were made after the tests. On the real stars of each test we drew
disc labels with an effect of known size and reran the test unchanged
(Table~\ref{tab:power}; \PwNHeld--\PwNFixed\ simulations per
effect). The effect is Orion's, another (in
brackets) or none, in odds per standard deviation of $\Lam^*$ (Orion's
\PrOriLamOR; T1's other is the age prediction) or Orion's age coefficient (T2,
T3; for T3, how often the result is as low as observed). Permuting the ages
among the subgroups gives $p = \AgPermP$ in Orion, \UscPermP\ in Upper
Scorpius and \TaPermP\ in Taurus.

\begin{table}
\centering
\caption{What the tests could have detected: per cent of simulations in which
  each test declares an effect, by injected effect (see text).}
\label{tab:power}
\begin{tabular}{llll}
\hline
test & Orion's & other & none \\
\hline
Upper Sco, primary & \PwUsOri & --- & \PwUsFp \\
Upper Sco, held-out & \PwUsHeldOri & \PwUsHeldSev\ (0.70) & \PwUsHeldFp \\
Taurus T1 & \PwTaOri & \PwTaPred\ (\TaPred) & --- \\
Taurus T2 & \PwTaTwo & --- & \PwTaTwoFp \\
Taurus T3 & \PwTaThree & \PwTaThreeHalf\ (half) & \PwTaThreeNull \\
\hline
\end{tabular}
\end{table}

\end{appendix}

\clearpage
\bibliographystyle{aasjournal}
\bibliography{refs}

\begin{thebibliography}{}
\expandafter\ifx\csname natexlab\endcsname\relax\def\natexlab#1{#1}\fi
\providecommand{\url}[1]{\href{#1}{#1}}
\providecommand{\dodoi}[1]{doi:~\href{http://doi.org/#1}{\nolinkurl{#1}}}
\providecommand{\doeprint}[1]{\href{http://ascl.net/#1}{\nolinkurl{http://ascl.net/#1}}}
\providecommand{\doarXiv}[1]{\href{https://arxiv.org/abs/#1}{\nolinkurl{https://arxiv.org/abs/#1}}}

\bibitem[{{Abdurro'uf} {et~al.}(2022)}]{abdurrouf2022}
{Abdurro'uf}, {et~al.} 2022, ApJS, 259, 35, \dodoi{10.3847/1538-4365/ac4414}

\bibitem[{Ansdell {et~al.}(2017)Ansdell, Williams, Manara, Miotello, Facchini,
  van~der Marel, Testi, \& van Dishoeck}]{ansdell2017}
Ansdell, M., Williams, J.~P., Manara, C.~F., {et~al.} 2017, AJ, 153, 240,
  \dodoi{10.3847/1538-3881/aa69c0}

\bibitem[{{Blaauw}(1964)}]{blaauw1964}
{Blaauw}, A. 1964, ARA\&A, 2, 213

\bibitem[{{Bovy}(2015)}]{bovy2015}
{Bovy}, J. 2015, ApJS, 216, 29, \dodoi{10.1088/0067-0049/216/2/29}

\bibitem[{{Brice{\~n}o} {et~al.}(2019)}]{briceno2019}
{Brice{\~n}o}, C., {et~al.} 2019, AJ, 157, 85, \dodoi{10.3847/1538-3881/aaf79b}

\bibitem[{{Buder} {et~al.}(2025)}]{buder2025}
{Buder}, S., {et~al.} 2025, PASA, 42, e051, \dodoi{10.1017/pasa.2025.26}

\bibitem[{Cook \& Stefanski(1994)}]{cook1994}
Cook, J.~R., \& Stefanski, L.~A. 1994, J. Am. Stat. Assoc., 89, 1314

\bibitem[{{Cui} {et~al.}(2012)}]{cui2012}
{Cui}, X.-Q., {et~al.} 2012, RAA, 12, 1197, \dodoi{10.1088/1674-4527/12/9/003}

\bibitem[{{Dolan} \& {Mathieu}(2001)}]{dolan2001}
{Dolan}, C.~J., \& {Mathieu}, R.~D. 2001, AJ, 121, 2124

\bibitem[{Eisner {et~al.}(2018)Eisner, Arce, Ballering, Bally, Andrews, Boyden,
  {et~al.}}]{eisner2018}
Eisner, J.~A., Arce, H.~G., Ballering, N.~P., {et~al.} 2018, ApJ, 860, 77,
  \dodoi{10.3847/1538-4357/aac3e2}

\bibitem[{Esplin \& Luhman(2019)}]{esplin2019}
Esplin, T.~L., \& Luhman, K.~L. 2019, AJ, 158, 54,
  \dodoi{10.3847/1538-3881/ab2594}

\bibitem[{{Gaia Collaboration} {et~al.}(2026){Gaia Collaboration}, Brown,
  Vallenari, {et~al.}}]{gaiadr4}
{Gaia Collaboration}, Brown, A. G.~A., Vallenari, A., {et~al.} 2026, {Gaia}
  Data Release 4. Content and Properties.
\newblock \doarXiv{2612.06191}

\bibitem[{Guarcello {et~al.}(2023)Guarcello, Drake, Wright, Albacete-Colombo,
  Clarke, Ercolano, {et~al.}}]{guarcello2023}
Guarcello, M.~G., Drake, J.~J., Wright, N.~J., {et~al.} 2023, ApJS, 269, 13,
  \dodoi{10.3847/1538-4365/acdd67}

\bibitem[{Guarcello {et~al.}(2007)Guarcello, Prisinzano, Micela, Damiani,
  Peres, \& Sciortino}]{guarcello2007}
Guarcello, M.~G., Prisinzano, L., Micela, G., {et~al.} 2007, A\&A, 462, 245,
  \dodoi{10.1051/0004-6361:20066124}

\bibitem[{Haworth {et~al.}(2018)Haworth, Clarke, Rahman, Winter, \&
  Facchini}]{haworth2018}
Haworth, T.~J., Clarke, C.~J., Rahman, W., Winter, A.~J., \& Facchini, S. 2018,
  MNRAS, 481, 452, \dodoi{10.1093/mnras/sty2323}

\bibitem[{{Hourihane} {et~al.}(2023)}]{hourihane2023}
{Hourihane}, A., {et~al.} 2023, A\&A, 676, A129,
  \dodoi{10.1051/0004-6361/202345910}

\bibitem[{{Hunt} \& {Reffert}(2023)}]{hunt2023}
{Hunt}, E.~L., \& {Reffert}, S. 2023, A\&A, 673, A114

\bibitem[{{Kounkel} {et~al.}(2018)}]{kounkel2018}
{Kounkel}, M., {et~al.} 2018, AJ, 156, 84, \dodoi{10.3847/1538-3881/aad1f1}

\bibitem[{Krolikowski {et~al.}(2021)Krolikowski, Kraus, \&
  Rizzuto}]{krolikowski2021}
Krolikowski, D.~M., Kraus, A.~L., \& Rizzuto, A.~C. 2021, AJ, 162, 110,
  \dodoi{10.3847/1538-3881/ac0632}

\bibitem[{{Luhman} \& {Esplin}(2020)}]{luhman2020}
{Luhman}, K.~L., \& {Esplin}, T.~L. 2020, AJ, 160, 44,
  \dodoi{10.3847/1538-3881/ab9599}

\bibitem[{{Mamajek}(2009)}]{mamajek2009}
{Mamajek}, E.~E. 2009, AIP Conf. Proc., 1158, 3

\bibitem[{Mann {et~al.}(2014)Mann, Di~Francesco, Johnstone, Andrews, Williams,
  Bally, Ricci, Hughes, \& Matthews}]{mann2014}
Mann, R.~K., Di~Francesco, J., Johnstone, D., {et~al.} 2014, ApJ, 784, 82,
  \dodoi{10.1088/0004-637X/784/1/82}

\bibitem[{{Martins} {et~al.}(2005){Martins}, {Schaerer}, \&
  {Hillier}}]{martins2005}
{Martins}, F., {Schaerer}, D., \& {Hillier}, D.~J. 2005, A\&A, 436, 1049,
  \dodoi{10.1051/0004-6361:20042386}

\bibitem[{Mauc{\'o} {et~al.}(2023)Mauc{\'o}, Manara, Ansdell, Bettoni, Claes,
  Alcal{\'a}, {et~al.}}]{mauco2023}
Mauc{\'o}, K., Manara, C.~F., Ansdell, M., {et~al.} 2023, A\&A, 679, A82,
  \dodoi{10.1051/0004-6361/202347627}

\bibitem[{Mustill {et~al.}(2022)Mustill, Lambrechts, \& Davies}]{mustill2021}
Mustill, A.~J., Lambrechts, M., \& Davies, M.~B. 2022, A\&A, 658, A199,
  \dodoi{10.1051/0004-6361/202140921}

\bibitem[{Parker(2020)}]{parker2020}
Parker, R.~J. 2020, R. Soc. Open Sci., 7, 201271, \dodoi{10.1098/rsos.201271}

\bibitem[{Ratzenb{\"o}ck {et~al.}(2023{\natexlab{a}})Ratzenb{\"o}ck,
  Gro{\ss}schedl, Alves, Miret-Roig, Bomze, Forbes, {et~al.}}]{ratzenbock2023b}
Ratzenb{\"o}ck, S., Gro{\ss}schedl, J.~E., Alves, J., {et~al.}
  2023{\natexlab{a}}, A\&A, 678, A71, \dodoi{10.1051/0004-6361/202346901}

\bibitem[{Ratzenb{\"o}ck {et~al.}(2023{\natexlab{b}})Ratzenb{\"o}ck,
  Gro{\ss}schedl, M{\"o}ller, Alves, Bomze, \& Meingast}]{ratzenbock2023}
Ratzenb{\"o}ck, S., Gro{\ss}schedl, J.~E., M{\"o}ller, T., {et~al.}
  2023{\natexlab{b}}, A\&A, 677, A59, \dodoi{10.1051/0004-6361/202243690}

\bibitem[{{Salgado}(2026)}]{salgado2026}
{Salgado}, J. 2026, A local-contrast statistic for stellar clustering in two
  and three dimensions: lodestar applied to Sco-Cen, Orion and the Carina
  Nebula with Gaia DR3 and DR4.
\newblock \doarXiv{2612.08373}

\bibitem[{{van Terwisga} \& Hacar(2023)}]{vanterwisga2023}
{van Terwisga}, S.~E., \& Hacar, A. 2023, A\&A, 673, L2,
  \dodoi{10.1051/0004-6361/202346135}

\bibitem[{Vincke \& Pfalzner(2016)}]{vincke2016}
Vincke, K., \& Pfalzner, S. 2016, ApJ, 828, 48,
  \dodoi{10.3847/0004-637X/828/1/48}

\bibitem[{Winter {et~al.}(2018)Winter, Clarke, Rosotti, Ih, Facchini, \&
  Haworth}]{winter2018}
Winter, A.~J., Clarke, C.~J., Rosotti, G., {et~al.} 2018, MNRAS, 478, 2700,
  \dodoi{10.1093/mnras/sty984}

\bibitem[{Winter \& Haworth(2022)}]{winter2022}
Winter, A.~J., \& Haworth, T.~J. 2022, EPJ Plus, 137, 1132,
  \dodoi{10.1140/epjp/s13360-022-03314-1}

\bibitem[{Winter {et~al.}(2020)Winter, Kruijssen, Longmore, \&
  Chevance}]{winter2020}
Winter, A.~J., Kruijssen, J. M.~D., Longmore, S.~N., \& Chevance, M. 2020,
  Nature, 586, 528, \dodoi{10.1038/s41586-020-2800-0}

\bibitem[{Zari {et~al.}(2018)Zari, Hashemi, Brown, Jardine, \&
  de~Zeeuw}]{zari2018}
Zari, E., Hashemi, H., Brown, A. G.~A., Jardine, K., \& de~Zeeuw, P.~T. 2018,
  A\&A, 620, A172

\end{thebibliography}

\end{document}